\documentclass[10pt,twocolumn,letterpaper]{article}

\usepackage[pagenumbers]{cvpr} %

\usepackage{multirow}  %
\usepackage[normalem]{ulem}  %

\definecolor{cvprblue}{rgb}{0.21,0.49,0.74}
\usepackage[pagebackref,breaklinks,colorlinks,allcolors=cvprblue]{hyperref}

\def\confName{CVPR}
\def\confYear{2027}

\title{The Illusion of Test-Time Reasoning in Multimodal Retrieval}

\author{Jianrui Zhang\thanks{Equal Contribution.}\\
\small{UW-Madison}
\and
Anirudh Sundara Rajan$^*$\\
\small{UW-Madison}
\and
Brandon Han\\
\small{UW-Madison}
\and
Soochahn Lee\\
\small{Kookmin University}
\and
Sukanta Ganguly\\
\small{NetApp, Inc.}
\and
Yong Jae Lee\\
\small{UW-Madison}
}

\begin{document}
\maketitle
\begin{abstract}
Reasoning embedders generate a chain of thought before producing a multimodal embedding, and report gains on benchmarks such as MMEB-V2 and RMIR at a large training and inference cost. We ask where these gains come from, and whether they are truly significant. Across five open reasoning embedders and all MMEB-V2 tasks, we compare each checkpoint with and without its own reasoning. The gains are small and concentrated in Video and Moment Retrieval, and a training-free mean-centering of the embeddings removes a large part of them: they are statistically significant for only three of the five models before centering and for two after. Centering helps most on video and on tasks outside the models' training data, where a shared offset in the embeddings favors frequent candidates over the correct ones. We find that removing the reasoning trace costs little, showing how models read their reasoning but do not strictly need it. Feeding the embedders short text in place of reasoning, on the other hand, consistently outperforms their own reasoning at a fraction of the inference cost. Our analysis shows why: the embedding token relies on the input rather than on the trace, and the trace matters mainly through the information it carries about the answer. The benefit seems to lie mostly in how these models are trained instead of their test-time reasoning traces.
\end{abstract}    
\section{Introduction}
\label{sec:intro}

\begin{figure}
    \centering
    \includegraphics[width=\linewidth]{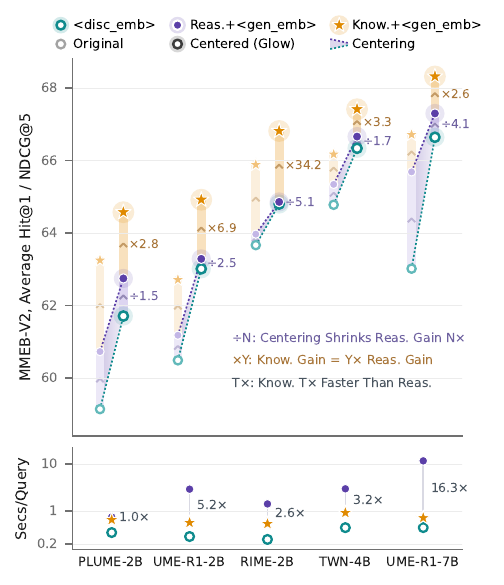}
    \caption{\textbf{Test-time reasoning offers limited gains in multimodal retrieval.} Across five reasoning embedders on MMEB-V2, 
    training-free mean-centering substantially closes the gap between discriminative and generative embeddings (top). Replacing reasoning with knowledge yields even larger improvements at substantially lower inference cost for CoT reasoners (bottom).}
    \label{fig:teaser}
\end{figure}

Vision-Language Models (VLMs)~\cite{liu2023llava,bai2025qwen25vltechnicalreport,bai2025qwen3-vltechnicalreport}, with their ability to process multimodal inputs, serve as powerful backbones that unify dense multimodal retrieval across various image, visual document, and video tasks~\cite{jiang2025vlm2vectrainingvisionlanguagemodels,meng2025vlm2vecv2advancingmultimodalembedding,zhang2025gmeimprovinguniversalmultimodal,li2026qwen3vlembeddingqwen3vlrerankerunifiedframework}. For certain tasks such as VQA, \citet{wei2023chainofthoughtpromptingelicitsreasoning} showed that using Chain-of-Thought allows a Large Language Model (and likewise a VLM) to reason step by step and achieve more accurate answers where zero-shot is less practical. Thus, \cite{he2026plume,lan2026umer1,wu2026rime,zhang2026thinkwhenneeded} extend this reasoning even into multimodal retrieval, showing significant performance boosts on standard benchmarks such as MMEB-V2~\cite{meng2025vlm2vecv2advancingmultimodalembedding} and reasoning-intensive benchmarks like RMIR~\cite{li2026rmir}.

Non-reasoning embedders use the hidden state of either the 
end-of-sequence (\texttt{<eos>}) token or the last token in the sequence and use cosine similarity to rank the most similar items between the query and each of the corpus entries. Such a process is almost instantaneous when compared to its reasoning counterpart, which requires autoregressive prediction token-by-token to generate thinking traces for each query/corpus entry. These embeddings are called ``generative" due to this nature, and the non-reasoning embedders (or the non-reasoning mode in reasoning embedders) are said to use ``discriminative" embeddings. While generative embeddings have demonstrated further empirical gains, the extent to which these gains can be attributed to test-time reasoning has not been critically examined in prior work.

In this work, we argue that the reported gains of reasoning embedders may create an illusion that test-time reasoning is responsible for these improvements. We demonstrate, such as in Figure~\ref{fig:teaser}, how across a wide range of families of reasoning embedders~\citep{lan2026umer1,he2026plume,wu2026rime,zhang2026thinkwhenneeded}, the gains brought by reasoning concentrate on Video and Moment Retrieval; for the remaining tasks, disabling reasoning hurts minimally. Furthermore, by applying a simple training-free mechanism of mean-centering the embeddings, we can reduce the reasoning gain between generative and discriminative embeddings by about half on average, after which the gain is statistically significant for only two of the five models, or one without the two tasks. We trace this to an offset shared by all embeddings: on trained tasks it reflects the answer distribution, but on unseen tasks it favors candidates that frequently appeared as 
positives during training but are rarely correct answers at 
test time, so centering acts as a cheap test-time adaptation. Using small VLMs to cheaply inject knowledge also improves the performance much more in most categories, and overall for every model, without generating long reasoning traces. Our further analyses indicate that the generative embedding relies more on the input rather than the trace it generates, and that the trace matters mainly through the information it carries about the answer. Our main finding is that, while reasoning-based embedding models improve retrieval performance, these gains can be attributed more to the training process than to test-time reasoning.

\section{Motivation}
We investigate the impact of test-time reasoning on multimodal retrieval. Figure~\ref{fig:teaser} shows that generative and discriminative embeddings from the same model often achieve comparable performance, despite differing in their use of test-time CoT. We further examine this observation through controlled experiments.

\textbf{Results on Reasoning-Intensive Benchmarks.}
We additionally evaluate on RMIR~\citep{li2026rmir}, a benchmark designed for reasoning-intensive retrieval where UME-R1~\cite{lan2026umer1} performs well. UME-R1 uses separate tokens for discriminative (\texttt{\detokenize{<disc_emb>}}) and generative (\texttt{\detokenize{<gen_emb>}}) embeddings, with a reasoning trace between them. We compare discriminative embeddings against generative embeddings with and without the reasoning trace to isolate the contribution of test-time CoT.
\begin{table}[t]
\centering
\small
\setlength{\tabcolsep}{5pt}
\caption{RMIR retrieval performance (R@20) across different
embedding configurations of UME-R1. Simply appending a \texttt{\detokenize{<gen_emb>}} without any CoT reasoning is barely different from using compute towards test-time CoT.}
\label{tab:rmir_reasoning}
\begin{tabular}{lcc}
\toprule
Embedding Configuration & UME-R1-2B & UME-R1-7B \\
\midrule
\texttt{\detokenize{<disc_emb>}} & 33.8 & 38.4 \\
\texttt{\detokenize{<gen_emb>}} (No CoT) & 33.9 & \textbf{40.9} \\
\texttt{\detokenize{<gen_emb>}} (CoT) & \textbf{34.3} & 40.6 \\
\bottomrule
\end{tabular}
\end{table}

We observe that, for both UME-R1-2B and UME-R1-7B, the performance difference between using \texttt{\detokenize{<gen_emb>}} with and without CoT reasoning is negligible. Specifically, removing the reasoning trace reduces R@20 by only 0.40 points (34.26 to 33.86) for UME-R1-2B, while slightly improving R@20 by 0.32 points (40.59 to 40.91) for UME-R1-7B. These results suggest that the generated reasoning traces contribute little to retrieval performance at least during inference, even on reasoning-intensive benchmarks.

\section{Related Work}
\label{sec:related}

\paragraph{Universal multimodal embedders.}
Dual encoders such as CLIP~\cite{radford2021learningtransferablevisualmodels}, BLIP~\cite{li2022blipbootstrappinglanguageimagepretraining} and SigLIP~\cite{zhai2023sigmoidlosslanguageimage} align images and text contrastively. VLM-based embedders read a single hidden state of a vision-language model after one forward pass: VLM2Vec~\cite{jiang2025vlm2vectrainingvisionlanguagemodels}, VLM2Vec-V2.0~\cite{meng2025vlm2vecv2advancingmultimodalembedding}, which introduced MMEB-V2, GME~\cite{zhang2025gmeimprovinguniversalmultimodal}, LamRA~\cite{liu2024lamralargemultimodalmodel} and Qwen3-VL-Embedding~\cite{li2026qwen3vlembeddingqwen3vlrerankerunifiedframework}. None generates text before embedding. We find that mean-centering barely changes or hurts these models, whereas it shrinks the reasoning gain of generatively trained embedders.
\vspace{-1em}
\paragraph{Reasoning-enhanced embedders.}
A recent line of work generates reasoning before the embedding token. UME-R1~\cite{lan2026umer1} trains one model with a discriminative token and a generative token that follows a chain of thought; RIME~\cite{wu2026rime} jointly optimizes generation and embedding; Think-When-Needed (TWN)~\cite{zhang2026thinkwhenneeded} decides per query whether to reason; PLUME~\cite{he2026plume} replaces the textual trace with a fixed number of latent steps. Several recent works have no public weights, including MMEmb-R1~\cite{wang2026mmembr1reasoningenhancedmultimodalembedding}, PILOT~\cite{yang2026posthocrewardsprivilegedreasoning}, TTE-Flash~\cite{cheng2026tteflashacceleratingreasoningbasedmultimodal}, VaME~\cite{wu2026vameexploringvariationallatent} and QASLR~\cite{chi2026enhancinglongvideovlmembeddings}. We exclude LaME~\cite{wu2026lamelearningthinklatent}, whose latent reasoning tokens are computed in a single forward pass and thus leave no generated trace to remove, and RGE~\cite{liu2025reasoningguidedembeddingsleveraging}, which targets MMEB-V1 image tasks.
A second design keeps reasoning outside the embedder: a separate model writes the reasoning and a discriminatively trained embedder reads it, as in Think-Then-Embed~\cite{cui2025tte}, Embed-RL~\cite{jiang2026embedrl} and UniME-R1~\cite{sun2026unimer1}, or simply using VLM-captioning before embedder training~\cite{zhang2026reasoningaugmentedrepresentationsmultimodalretrieval}. We do not evaluate them as they are not trained generatively. 

\vspace{-1em}
\paragraph{Does reasoning help retrieval?}
Several methods find reasoning helping only on some inputs~\cite{zhang2026thinkwhenneeded,wang2026mmembr1reasoningenhancedmultimodalembedding,hao2026tracetaskadaptivereasoningrepresentation,luo2026learningthinkutilityguidedadaptive}, and~\cite{chan2026reasoningmodelsenhanceembedding} find that initializing text embedders from reasoning-tuned LLMs brings no benefit. \cite{fan-etal-2026-reasoning} show for UME-R1 that generative embedding helps where discriminative margin is small and routes between the two. We differ in three ways: we study five instead of only one model, we explain the gap instead of routing around it, and we replace reasoning with short text at 2--16$\times$ lower cost.

\vspace{-1em}
\paragraph{Query expansion with generated text.}
Our injection relates to LLM-based query expansion such as HyDE~\cite{gao2022precisezeroshotdenseretrieval} and Query2doc~\cite{wang2023query2docqueryexpansionlarge}, which add generated pseudo-documents to the query. Follow-up analyses attribute much of their gain to knowledge leaked from the generator~\cite{yoon2025hypotheticaldocumentsknowledgeleakage}.
We use injection specifically for knowledge: we place a few words from a small VLM in the reasoning slot of a generatively trained multimodal embedder both as a drop-in replacement for its own trace and as a probe of what the trace contributes.

\vspace{-1em}
\paragraph{Embedding geometry.}
Contextual and contrastive embeddings are anisotropic~\cite{ethayarajh2019contextualcontextualizedwordrepresentations,liang2022mindgapunderstandingmodality}, and removing the mean and dominant directions~\cite{mu2018allbutthetopsimpleeffectivepostprocessing}, normalizing flows~\cite{li2020sentenceembeddingspretrainedlanguage} or whitening~\cite{su2021whiteningsentencerepresentationsbetter} improve similarity search; hubness corrections like CSLS~\cite{conneau2018wordtranslationparalleldata} serve the same purpose and underlie SURE~\cite{fan-etal-2026-reasoning}. Mean-centering is the simplest, and we do not claim it as new. It is also the most effective, which we demonstrate in Supp. \S~6. Our point is that the offset it removes is much larger in generatively trained embedders and accounts for much of their reasoning gain.

\section{Method}
In this section, we briefly explain the methods we used to reveal the inefficacy of using test-time reasoning for retrieval. We discuss how our mean-centering technique works in \S~\ref{sec:mean center} and how we further improve these embedders while saving time using cheap injection in \S~\ref{sec: cheap inject}.

\subsection{Mean Centering}
\label{sec:mean center}
Many reasoning embedders, such as UME-R1~\cite{lan2026umer1}, report performance gains over their own non-reasoning readouts by about 1-2 points. However, we show that a simple inference-time technique shrinks these gains on average by more than half (35 to 80\%), reducing the number of models with statistically significant reasoning gains.

Typically, a retrieval system serves a set of queries against 
a given corpus. Benchmarks such as MMEB-V2 capture various such 
settings through individual retrieval tasks. Consider one such retrieval task with $Q$ queries and $C$ corpus entries. Each query $Q_i$ and corpus entry $C_j$, where $i\in\{1,2,\dots,Q\}$ and $j\in\{1,2,\dots,C\}$, is processed by the embedder, whether discriminatively or generatively, yielding features $F_{Q_i}$ and $F_{C_j}$. The conventional procedure for finding the best-matching corpus entry for query $Q_i$ is to compute the cosine similarity between $F_{Q_i}$ and every corpus entry and take the max. The score is computed as:
\begin{equation*}
    s_{\text{orig}}(Q_i, C_j)
    = \frac{F_{Q_i}^{\top} F_{C_j}}{\lVert F_{Q_i}\rVert_2 \, \lVert F_{C_j}\rVert_2}
\end{equation*}

Then the best-matching corpus entry for $Q_i$ is $\arg\max_{j} s_{\text{orig}}(Q_i, C_j)$. We show that, before scoring, it helps to ``center'' each query feature around the mean of all query features in the task, and likewise for the corpus:
\begin{equation*}
    \tilde{F}_{Q_i} = F_{Q_i} - \mu_Q, \quad \mu_Q = \frac{1}{Q}\sum_{i'=1}^{Q} F_{Q_{i'}},
\end{equation*}
\begin{equation*}
    \tilde{F}_{C_j} = F_{C_j} - \mu_C, \quad \mu_C = \frac{1}{C}\sum_{j'=1}^{C} F_{C_{j'}}.
\end{equation*}
The goal of this step is to make each query as distinguishable as possible from the other queries in the task, and likewise for the corpus. The new score is then computed on the centered features:
\begin{equation*}
    s_{\text{centered}}(Q_i, C_j)
    = \frac{\tilde{F}_{Q_i}^{\top} \tilde{F}_{C_j}}{\lVert \tilde{F}_{Q_i}\rVert_2 \, \lVert \tilde{F}_{C_j}\rVert_2},
\end{equation*}
and the retrieved entry becomes $\arg\max_{j} s_{\text{centered}}(Q_i, C_j)$.

We acknowledge that in real-world usage, the ``entire" query set is impossible to obtain as queries usually arrive in an online fashion. We thus provide an ablation in \S~\ref{sec:query batch sweep} to demonstrate how by only using 25--50 queries, we can obtain a good sample mean used for query centering.

\subsection{Cheap Knowledge and Visual Context Injection}
\label{sec: cheap inject}
The second method we implement is to replace costly reasoning trace generation with knowledge injection from another VLM. We argue that reasoning can organize what the model knows, but it cannot add knowledge the model lacks, e.g., if the model never knew what an Eiffel Tower is, it would still not know after spending 1000 tokens on reasoning. We thus propose to use larger and/or newer models to instead directly inject missing knowledge cheaply into the reasoning embedders. Namely, we use two models, Qwen2.5-VL-7B~\cite{bai2025qwen25vltechnicalreport}, the ``namer", and Qwen3-VL-2B~\cite{bai2025qwen3-vltechnicalreport}, the ``captioner". We use the larger 7B model to directly provide a label for image classification, an entity name for image retrieval, and a short answer to QA tasks, each limited to at most 5 words.  The smaller yet newer 2B model is used to provide short captions of about 10 to 60 words to videos, visual documents, and certain image tasks as crucial context that helps the embedders understand the task at hand. Injected embeddings also benefit from mean-centering while being at least 2$\times$ faster than reasoning trace generation and about as fast as latent reasoning. The two helpers add about 20\,GB of model weights, which can be hosted separately and shared across embedders. We provide an ablation as well to justify the use of these models in \S~\ref{sec:namer vs captioner ablation}.

\begin{table*}[t]
\centering
\small
\caption{Performance gap before and after centering on all MMEB-V2 tasks.
$\Delta$: reasoning readout minus no-reasoning readout (absolute scores in Figure~\ref{fig:teaser} and Supp. \S~1).
Centered: queries minus the mean query embedding of the task, candidates minus the candidate-pool mean. Hit@1 for Image and Video tasks, while NDCG@5 for VisDoc.
Bold: centered $\Delta$ smaller than the original $\Delta$. $p$: paired t-test over tasks that the reasoning gain is zero, with / without video and moment retrieval; bold $p$: $p<.05$, indicating significance. The gain is significant for three of the five models originally and for two after centering; without VR and MR, only one is after centering. We show that simple mean-centering reduces the gap for every model, making the reasoning gains much less significant than they may be perceived. }
\label{tab:centering}
\begin{tabular}{lcccccc}
\toprule
 & \multicolumn{4}{c}{$\Delta$ Original $\rightarrow\Delta$ Centered} & \multicolumn{2}{c}{$p$ (w/ / w/o VR \& MR)} \\
\cmidrule(lr){2-5}\cmidrule(lr){6-7}
Model & Overall & Image & Video & VisDoc & Orig. & Cent. \\
\midrule
UME-R1-2B~\cite{lan2026umer1} & +0.69 $\rightarrow$ \textbf{+0.27} & +0.30 $\rightarrow$ \textbf{+0.20} & +2.45 $\rightarrow$ \textbf{+0.77} & $-$0.04 $\rightarrow$ +0.02 & .056 / .27 & .23 / .28 \\
UME-R1-7B~\cite{lan2026umer1} & +2.67 $\rightarrow$ \textbf{+0.66} & +0.24 $\rightarrow$ \textbf{+0.22} & +9.88 $\rightarrow$ \textbf{+1.83} & +0.90 $\rightarrow$ \textbf{+0.44} & \textbf{.002} / \textbf{.028} & \textbf{.015} / .16 \\
PLUME-2B~\cite{he2026plume}  & +1.59 $\rightarrow$ \textbf{+1.04} & +1.84 $\rightarrow$ \textbf{+1.26} & +1.88 $\rightarrow$ \textbf{+0.75} & +0.99 $\rightarrow$ \textbf{+0.91} & \textbf{.001} / \textbf{.001} & \textbf{.001} / \textbf{.001} \\
RIME-2B~\cite{wu2026rime}   & +0.30 $\rightarrow$ \textbf{+0.06} & +0.15 $\rightarrow$ \textbf{$-$0.09} & +0.08 $\rightarrow$ \textbf{$-$0.14} & +0.70 $\rightarrow$ \textbf{+0.44} & .12 / .12 & .73 / .71 \\
TWN-4B~\cite{zhang2026thinkwhenneeded}    & +0.56 $\rightarrow$ \textbf{+0.32} & +0.12 $\rightarrow$ \textbf{+0.02} & +1.51 $\rightarrow$ \textbf{+0.81} & +0.52 $\rightarrow$ \textbf{+0.41} & \textbf{.024} / \textbf{.030} & .19 / .24 \\
\bottomrule
\end{tabular}
\end{table*}

When we input videos to the VLMs, we always use 8 uniformly sampled frames to match the inputs of the embedders to avoid performance gains from increased temporal context. For the Moment Retrieval category, we surprisingly find that removing the video from the query with only an empty reasoning trace not only speeds up retrieval tremendously but also substantially improves performance. We thus do not inject for this particular task. When we do inject knowledge into CoT reasoners, we remove the reasoning trace between \texttt{<think>} and \texttt{</think>} and the generated answer/summary between \texttt{<answer>} and \texttt{</answer>}, if applicable. For short facts, we insert the information in between the thinking tags and nothing in between the answer tags. For descriptive captions, we instead directly inject the description in between the answer tags with nothing in between the thinking tags. If a model has no answer tags, the thinking slot is used. For latent embedders like PLUME~\cite{he2026plume} that do not generate reasoning traces but instead perform latent reasoning steps, our experimentation shows that injecting between the thinking tags and disabling latent steps works best. We provide detailed prompts for generation and injection in Supp. \S~4.

\section{Experiments}

In this section, we present a series of experiments to investigate the contribution of test-time reasoning to multimodal retrieval. We first examine how mean-centering affects the performance gap between generative and discriminative embeddings in \S~\ref{sec: centering results}, whether it also works on non-reasoning embedders in \S~\ref{sec:centering with non-reasoning} and how many queries it needs in \S~\ref{sec:query batch sweep}, followed by an analysis of what information generative embeddings rely on in \S~\ref{sec:h1}. We then explore knowledge injection as a cheaper alternative to test-time reasoning in \S~\ref{sec: injection results}, followed by a comparison of its effectiveness with an existing approach in \S~\ref{sec:compare with sure}, and an ablation of the VLMs used for injection in \S~\ref{sec:namer vs captioner ablation}. 
\subsection{Centering Consistently Reduces Gain Gap}
\label{sec: centering results}

We first demonstrate how simple mean-centering as mentioned in \S~\ref{sec:mean center} can consistently reduce the performance gap brought by reasoning across five reasoning embedders on the MMEB-V2~\cite{meng2025vlm2vecv2advancingmultimodalembedding} benchmark. Specifically, we evaluate the UME-R1 series~\cite{lan2026umer1}, RIME~\cite{wu2026rime} and Think-When-Needed~\cite{zhang2026thinkwhenneeded} models, which are CoT reasoners, as well as PLUME~\cite{he2026plume}, the only open-source latent reasoning embedder we could find.

The results are shown in Table~\ref{tab:centering} and Figure~\ref{fig:teaser}, with per-category results in Supp. \S~1. Centering improves both readouts of every model, and the reasoning gain shrinks by about half on average and up to 5$\times$. Paired t-tests over the 78 tasks show that this gain is significant ($p<0.05$) for only three of the five models before centering and for two after it. The largest gain, UME-R1-7B's, shrinks by more than two thirds: it comes mostly from video retrieval, where the discriminative embedding nearly collapses (12.9 Hit@1; mean pairwise query cosine 0.95--0.98 on DiDeMo, MSR-VTT and YouCook2) and centering alone lifts it to 34.5. Without the 8 video and moment retrieval tasks, its gain falls from 2.67 to 0.69 points, and after centering only PLUME-2B's latent reasoning keeps a significant gain. We measure this geometry across models in Supp. \S~6, where we show the following: reasoning embedders are mostly more anisotropic and consistently more hub-prone than non-reasoning embedders; centering helps more where anisotropy is higher; whitening, all-but-the-top and CSLS do not match it. The centering gain is largest on video and on image tasks outside the models' training distribution (Supp. \S~8): on trained image tasks, training already aligns the offset with the answer distribution, whereas on unseen tasks it favors frequent candidates that are not the answers. Centering removes it using the test task's own mean, acting as a cheap test-time adaptation (Supp. \S~9). The reported reasoning gains thus overstate the contribution of reasoning itself during test time.

\subsubsection{Centering Mainly Helps Generative Embedders}
\label{sec:centering with non-reasoning}

A natural question is whether mean-centering also benefits purely discriminative embedding models. To investigate this, we evaluate VLM2Vec-V2.0~\citep{meng2025vlm2vecv2advancingmultimodalembedding} and Qwen3-VL-Embedding-2B/8B~\citep{li2026qwen3vlembeddingqwen3vlrerankerunifiedframework}.

We report the results in Table~\ref{tab:centering_nonreasoning}. Unlike reasoning-based embedders, purely discriminative models do not exhibit consistent improvements from mean-centering. In fact, mean-centering slightly degrades the performance of Qwen3-VL-Embedding-2B and 8B by 0.63 and 0.82 points, respectively, while yielding only a marginal improvement of 0.36 points for VLM2Vec-V2.0. These findings suggest that the benefits of mean-centering are not universal across embedding models, but are instead particularly pronounced for generatively trained embedders, in both their discriminative and generative readouts. Supp. \S~9 shows why: Qwen3-VL-Embedding has few queries whose clear preference the offset overrules, and VLM2Vec, while showing the same out-of-distribution pattern, loses more on in-distribution tasks.

\subsubsection{Obtaining a Good Query Mean Estimate}
\label{sec:query batch sweep}
\begin{figure}[t]
    \centering
    \includegraphics[width=\linewidth]{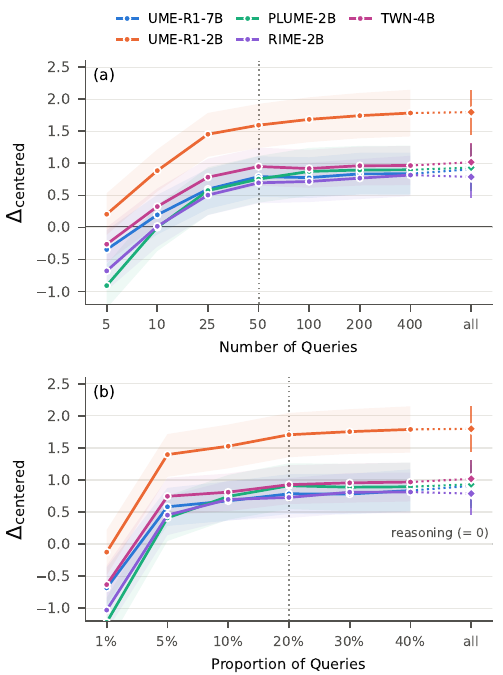}
    \caption{Using a different number/portion of queries to compute the feature mean for query centering. $\Delta_\mathrm{centered}$: the centered no-reasoning readout minus the original reasoning readout, on held-out queries not used for the mean. Shaded area represents the 95\% CI. Using only 25--50 queries, or only 10--20\% of all queries, is enough to obtain near-optimal performance.}
    \label{fig:batch count sweep}
\end{figure}

It turns out that knowing the entire query set is unnecessary for mean centering. In Figure~\ref{fig:batch count sweep}, we randomly sample either a fixed number or a fixed portion of the queries and only use them for the mean. The figure shows that even though using too few queries hurts, using 25--50 queries or using 10--20\% of the total queries in the task is already almost optimal for all 5 models. This demonstrates the feasibility of mean centering in real-world scenarios, where one can simply use a very small number of queries to fix the mean for incoming computation. We demonstrate in Supp. \S~7 that the query and corpus in fact have different distributions, and thus we have to keep two sets of means.

\begin{table}[t]
\centering
\small
\setlength{\tabcolsep}{2pt}
\caption{Mean-centering on non-reasoning embedders across
all 78 MMEB-V2 tasks, following the protocol in
Table~\ref{tab:centering}.}
\label{tab:centering_nonreasoning}
\begin{tabular}{lcccc}
\toprule
 & \multicolumn{4}{c}{$\Delta$ Centered $-$ Original} \\
\cmidrule(lr){2-5}
Model & Overall & Image & Video & VisDoc \\
\midrule
VLM2Vec-V2.0~\cite{meng2025vlm2vecv2advancingmultimodalembedding} & +0.36 & $-$1.40 & +3.40 & +0.73 \\
Qwen3-VL-Embedding-2B~\cite{li2026qwen3vlembeddingqwen3vlrerankerunifiedframework} &  $-$0.63 & $-$0.81 & +0.33 & $-$1.09 \\
Qwen3-VL-Embedding-8B~\cite{li2026qwen3vlembeddingqwen3vlrerankerunifiedframework} &  $-$0.82 & $-$1.11 & +0.08 & $-$1.08 \\
\bottomrule
\end{tabular}
\end{table}

\subsection{Generative Embeddings Rely Much More on the Input Than Their Own Traces}
\label{sec:h1}

With the above result, we question whether reasoning is useful at all during inference. We thus conduct an ablation where we block attention to the generated reasoning trace from every later token (the answer and the embedding token), vs.\ blocking only the embedding token from attending to the input query/candidate. In the latter, the trace and answer were computed from the full input, so input information can still reach the embedding through them. 

\begin{figure}[t]
    \centering
    \includegraphics[width=\linewidth]{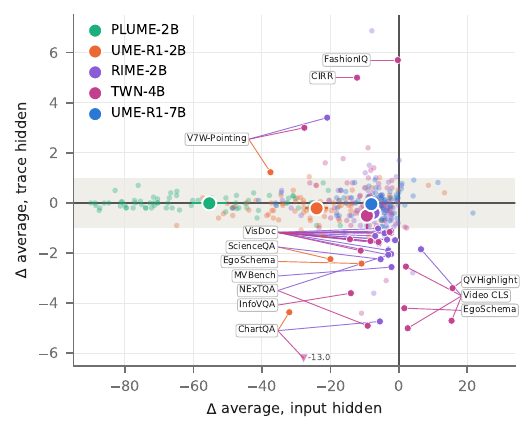}
    \caption{The performance of each model on every single MMEB-V2 task rendered as dots. Input matters much more than the trace during generative embedding, as most dots stay in the gray strip.}
    \label{fig:h1}
\end{figure}

The results are visualized in Figure~\ref{fig:h1}, where we plot the performance of each model on every single MMEB-V2 task. Notably, all model averages and most individual tasks stay within a $\pm1$ point range when we remove the trace from the embedding stage (the gray strip), while removing the input can result in a much wider range of drops, many with drops of more than 40 points. On average, hiding the trace changes performance by $-0.5$ to $0.0$ points for every model (e.g., UME-R1-7B: $-0.05$), while hiding the input costs $-7.4$ (RIME-2B) to $-55.3$ points (PLUME-2B). 
Specifically, almost all of UME-R1-7B and PLUME-2B's task performances lie within the strip, suggesting that reasoning traces are generally not useful for many retrieval tasks during inference; rather, the generative embedding relies more on reading the input directly. We do not rule out that generative training gives the models this capability; we only study their inference-side behaviors.

The model's short answer stays visible in the trace-hidden condition; removing everything the model generates (an empty trace) costs only 0.4 (UME-R1-7B) and 0.8 points (UME-R1-2B) overall, as seen in Table~\ref{tab:sure} and Supp. \S~5 for the other models. For UME-R1-7B, the empty trace already recovers 2.4 of the 2.8 points that reasoning adds over the discriminative embedding (65.5 vs.\ 63.1 and 65.9). This again suggests that most of its gain derives from the generative readout rather than the reasoning.

The trace is not simply ignored, however. As in Table~\ref{tab:trace_content}, replacing it with another query's trace costs 2--3 points, and the trace of a query with the same label helps by $\sim3$ points while one with a different label hurts by as much, yet deleting half of its sentences changes nothing. This suggests that the model does read its trace, but what matters in the trace is the information it carries about the answer. If so, stating that information directly without reasoning could work as well or better, which we test in \S~\ref{sec: injection results}.

We also analyze the quadrants outside the strip, each shedding light on how these embedders perform.

\vspace{-1em}
\paragraph{Upper-Left Quadrant} indicates tasks where the model actually performed better without the trace while still worse without the input. There are quite a few points clustered near the strip; we thus focus on the few outliers, namely Visual7W-Pointing from 3 separate models, an image grounding task, and CIRR and FashionIQ from TWN-4B, two composed image retrieval tasks. Though these few points do not warrant a general conclusion, one may presume that the models are better off not reasoning in elementary tasks like grounding, and that TWN-4B's reasoning about how the edited target should look may mislead itself on composed retrieval.

\vspace{-1em}
\paragraph{Lower-Right Quadrant} indicates cases opposite to our hypothesis, where hiding the trace hurts, while hiding the input actually helps. Yet, there are only a very small number of points in this quadrant, mostly TWN-4B on video tasks such as video classification, QVHighlights (Moment Retrieval) and EgoSchema (Video QA). This in fact somewhat matches our discovery in \S~\ref{sec: injection results} where removing the query video from Moment Retrieval actually helps much more than any reasoning/injection. For this figure specifically, it suggests that TWN may benefit from a similar mechanism, where its own trace is less confusing than the 8 frames of dense visual information.

\vspace{-1em}
\paragraph{Lower-Left Quadrant} indicates cases where removing either trace or input hurts, which is what reasoning embedder papers argue. Yet, we only see here a subset of tasks from mostly two categories: VisDoc and QA. VisDoc tasks are rather concentrated within the $(-1, -2)$ range when trace is hidden, indicating slightly more reliance on the trace. QA tasks, on the other hand, see a worse drop, with ChartQA dropping $-4$, $-4.5$ and one even $-13$ points. This is not particularly surprising because QA tasks are what Chain-of-Thought reasoning is designed for; the answer must be derived from both the input and the model's own thinking. On the other hand, the input dominates even here: hiding the trace costs about 1--2 points on VisDoc and 4--5 on ChartQA (13 for TWN-4B), while hiding the input usually costs more on the same tasks. We again hypothesize that what the trace contributes on these tasks is information that a non-reasoning model provides more cheaply, not a reasoning process the input lacks, which we test in \S~\ref{sec: injection results}. Tasks such as classification and dense retrieval are mostly absent from this quadrant, indicating that those categories may not require reasoning in the first place.

\paragraph{PLUME's Closing Tokens Act as Registers.}
We further investigate whether PLUME's generative embeddings derive their advantage from latent reasoning or from the representations formed by the tokens surrounding it. PLUME's generative sequence takes the form
\[
\footnotesize
\texttt{<think><bot>}
\;\underbrace{z_1,\ldots,z_8}_{\text{latent reasoning}}\;
\texttt{<eot></think>}
\;\texttt{<gen\_emb>},
\]
where the final token produces the retrieval embedding. To disentangle the contributions of latent reasoning and structural tokens, we selectively mask attention to different parts of this sequence. Specifically, we compare (i) masking the final embedding token's access to the closing tokens (\texttt{\detokenize{<eot></think>}}) and (ii) blocking the latent reasoning states from both the closing tokens and the final embedding token, thereby eliminating both direct and indirect attention paths from the latent states to the readout.

\begin{table}[t]
\centering
\footnotesize
\setlength{\tabcolsep}{4pt}
\begin{tabular}{@{}p{0.73\columnwidth}r@{}}
\toprule
\textbf{Attention intervention} & \textbf{$\Delta$ Score} \\
\midrule
Closing tokens are masked & $-6.72$ \\
Latent reasoning is masked & $-0.008$ \\
\bottomrule
\end{tabular}
\caption{\textbf{Attention ablations on PLUME's generative embedding.} We mask the final \texttt{\detokenize{<gen_emb>}} token's attention to the closing tokens (\texttt{\detokenize{<eot></think>}}), or block both the closing tokens and final readout from attending to the latent reasoning states. Masking the closing tokens causes a 6.72-point drop, whereas blocking the latent states has negligible effect, suggesting that the generative readout relies on information aggregated from the input through the closing tokens rather than on latent reasoning, consistent with \S~\ref{sec:h1}, where hiding the latent states changes the average over all 78 MMEB-V2 tasks by $-$0.01 points.}
\label{tab:plume-registers}
\end{table}

\begin{table*}[t]
\centering
\small
\caption{Replacing the trace with non-reasoning text using UME-R1-7B on all 78 MMEB-V2 tasks.
Injection: using text from an external VLM as in \S~\ref{sec: cheap inject} instead of the reasoning trace; Centered: with centering as in Table~\ref{tab:centering}. Speedup: measured single-query latency (batch size 1 using one RTX 3090, CoT and injection text generation time included) of UME-R1-7B's own reasoning over the cheap pipeline's. Text from $^\dagger$Qwen2.5-VL-7B or $^\star$Qwen3-VL-2B. Even without Moment Retrieval (MR), our injection method still improves overall. Bold: best; underlined: second best (uncentered columns).}
\label{tab:cheap_text}
\begin{tabular}{lccccccll}
\toprule
Category & Tasks & No Reas. & Reas. & Inj. & Inj. Centered & Speedup & \multicolumn{1}{c}{Query Injection} & \multicolumn{1}{c}{Corpus Injection} \\
\midrule
Image CLS               & 10 & \underline{67.2} & \underline{67.2} & \textbf{67.7} & 69.6 & 11$\times$ & Short Answer$^\dagger$ & - \\
Image Retrieval         & 12 & \textbf{72.2} & 71.9 & \underline{72.1} & 71.4 & 26$\times$ & Short Answer$^\dagger$ & - \\
Image QA                & 10 & 67.1 & \underline{68.9} & \textbf{70.3} & 71.6 & 12$\times$ & Short Answer$^\dagger$ & - \\
Image Grounding         & 4 & \underline{86.0} & 84.8 & \textbf{86.5} & 87.0 & 21$\times$ & Target Description$^\star$ & Crop Captions$^\star$ \\
Video CLS               & 5 & 46.6 & \underline{48.4} & \textbf{50.9} & 57.0 & 10$\times$ & Video Captions$^\star$ & - \\
Video QA                & 5 & 58.9 & \underline{60.7} & \textbf{61.8} & 62.1 & 10$\times$ & Short Answer$^\dagger$ & - \\
Video Retrieval         & 5 & 12.9 & \underline{38.0} & \textbf{38.9} & 41.2 & 36$\times$ & Target Description$^\star$ & Video Captions$^\star$ \\
Moment Retrieval        & 3 & 29.1 & \underline{40.6} & \textbf{51.7} & 53.2 & 302$\times$ & None, Video Dropped & - \\
VisDoc                  & 24 & 70.1 & \textbf{71.0} & \underline{70.8} & 72.9 & 166$\times$ & - & VisDoc Captions$^\star$ \\
\midrule
All (w/o MR)            & 75 & 64.4 & \underline{66.7} & \textbf{67.3} & 68.9 & 16$\times$ &  & \\
All                     & 78 & 63.0 & \underline{65.7} & \textbf{66.7} & 68.3 & 16$\times$ &  & \\
\bottomrule
\end{tabular}
\end{table*}

As shown in Table~\ref{tab:plume-registers}, removing access to the closing tokens causes a substantial 6.72-point drop, indicating that the final embedding relies heavily on their contextualized representations. Surprisingly, blocking all information flow from the latent reasoning states to both the closing tokens and the final readout has virtually no effect ($-0.008$ points). These findings suggest that the closing tokens function as \emph{registers}, aggregating information directly from the input rather than relying on the intermediate latent reasoning computation. Thus, the benefit of PLUME's generative readout appears to arise largely from these additional representation slots, rather than from the latent reasoning states themselves. This is also consistent with approaches such as LaME~\citep{wu2026lamelearningthinklatent}, which improve retrieval through additional learnable tokens rather than inference-time reasoning.

\subsection{Injection is Faster and More Helpful}
\label{sec: injection results}

\S~\ref{sec:h1} suggests that the trace matters mainly through the answer it carries; we therefore replace it with a short text that states this information. Figure~\ref{fig:teaser} shows not only the gap reduced by centering, but also the superior performance gains and speedups with cheap knowledge injection from small VLMs compared to the models' own reasoning as in \S~\ref{sec: cheap inject}. Detailed results of UME-R1-7B are reported in Table~\ref{tab:cheap_text}, while those of the other models are in Supp. \S~2. Qualitative examples of both centering and injection for all five models are in Supp. \S~10. Since for Moment Retrieval, we did not ``inject" any knowledge, we provide two averages, one with and one without this task.

\begin{table}[t]
\centering
\footnotesize
\setlength{\tabcolsep}{3pt}
\caption{Editing UME-R1's own query reasoning trace, averaged over all MMEB-V2 tasks with 95\% CI. First half: the trace truncated to its first half; Half deleted: half of its sentences removed at random; Other query / Same label / Diff. label: replaced by the trace of another query, of a query with the same label, or with a different label. $^\dagger$The 29 tasks with text labels.}
\label{tab:trace_content}
\begin{tabular}{lcc}
\toprule
Trace edit & UME-R1-2B & UME-R1-7B \\
\midrule
First half & $-$0.11 [$-$0.20, $-$0.03] & +0.02 [$-$0.06, +0.11] \\
Half deleted & $-$0.15 [$-$0.25, $-$0.06] & +0.10 [+0.01, +0.18] \\
Other query & $-$2.80 [$-$3.01, $-$2.57] & $-$2.11 [$-$2.30, $-$1.92] \\
Same label$^\dagger$ & +2.74 [+2.23, +3.28] & +3.03 [+2.51, +3.55] \\
Diff. label$^\dagger$ & $-$2.43 [$-$2.84, $-$2.01] & $-$3.13 [$-$3.61, $-$2.64] \\
\bottomrule
\end{tabular}
\end{table}

As shown in Figure~\ref{fig:teaser}, knowledge injection provides a much more consistent improvement than reasoning, especially after centering, where injection gains keep 46--91\% of their size while reasoning gains keep only 20--65\%, so that reasoning gains are often less than half of the injection gains. The breakdown of UME-R1-7B shows that cheap text beats the model's own reasoning in 8 of the 9 categories, falling behind only on VisDoc by 0.2 points. Overall, using injection brings improvements over the models' own reasoning for every model, the largest reaching 2.2 points without and 2.5 points with Moment Retrieval tasks.

We can see not only larger gains but also the decent amount of time we save. We measured the time spent on average to process a single query, plus the time needed to generate the CoT or the injected text. Over the 4 CoT models, we show a 16$\times$ speedup on the largest 7B model, and a 2--5$\times$ speedup for the smaller ones. For the latent reasoning model PLUME with 8 fixed steps, our cheap text with 0 steps is just as fast yet performs substantially better. These results do not mean that reasoning is useless. Rather, the information it adds can be supplied much more cheaply: a few words from a small VLM match or exceed the model's own reasoning at a fraction of the cost.

\begin{table}[t]
\centering
\small
\setlength{\tabcolsep}{3pt}
\caption{Comparison with SURE~\cite{fan-etal-2026-reasoning} on MMEB-V2. Empty Trace: UME-R1's generative embedding with no trace. $^\dagger$Without the 4 OOD tasks (2 have off-by-one labels in the standard release and are thus unreproducible on our end); All: 74 tasks. Gray: centering, unranked; Bold: best; underlined: 2nd best (per model size); Speedup: bold marks the fastest that outperforms reasoning.}
\label{tab:sure}
\begin{tabular}{lccccc}
\toprule
 & Image & Video & VisDoc$^\dagger$ & All & Speedup \\
\midrule
\multicolumn{6}{l}{\textit{UME-R1-2B~\cite{lan2026umer1}}} \\
\quad + No Reas. & 66.3 & 39.7 & 68.8 & 60.5 & 10$\times$ \\
\quad + Reasoning & 66.6 & 42.1 & 68.9 & 61.3 & 1.0$\times$ \\
\quad + SURE~\cite{fan-etal-2026-reasoning} & \underline{67.4} & \underline{45.5} & \textbf{71.1} & \textbf{63.1} & $\leq$1.0$\times$ \\
\quad + Empty Trace & 65.6 & 41.3 & 68.7 & 60.5 & $\approx$10$\times$ \\
\quad \quad + \textit{Injection} & \textbf{67.6} & \textbf{46.0} & \underline{69.2} & \underline{62.8} & \textbf{5.2$\times$} \\
\textcolor{gray}{\quad \quad \quad+ \textit{Cent.}} & \textcolor{gray}{68.7} & \textcolor{gray}{50.9} & \textcolor{gray}{71.1} & \textcolor{gray}{65.0} & \textcolor{gray}{5.2$\times$} \\
\midrule
\multicolumn{6}{l}{\textit{UME-R1-7B~\cite{lan2026umer1}}} \\
\quad + No Reas. & 70.9 & 37.8 & 71.7 & 63.1 & 26$\times$ \\
\quad + Reasoning & 71.2 & 47.6 & 72.9 & 65.9 & 1.0$\times$ \\
\quad + SURE~\cite{fan-etal-2026-reasoning} & \underline{71.9} & \textbf{50.7} & \textbf{74.7} & \textbf{67.5} & $\leq$1.0$\times$ \\
\quad + Empty Trace & 70.5 & 46.9 & \underline{73.2} & 65.5 & $\approx$26$\times$ \\
\quad \quad + \textit{Injection} & \textbf{72.0} & \textbf{50.7} & 72.6 & \underline{67.0} & \textbf{16.3$\times$} \\
\textcolor{gray}{\quad \quad \quad+ \textit{Cent.}} & \textcolor{gray}{72.7} & \textcolor{gray}{53.4} & \textcolor{gray}{74.6} & \textcolor{gray}{68.5} & \textcolor{gray}{16.3$\times$} \\
\bottomrule
\end{tabular}
\end{table}

\subsubsection{Comparison with SURE}
\label{sec:compare with sure}
Table~\ref{tab:sure} compares our cheap injection method with SURE~\cite{fan-etal-2026-reasoning}, a recent method that routes each query between UME-R1's discriminative and reasoning embeddings using only the structure of the task's score matrices without retraining. Injection alone comes close to SURE overall (62.8 vs.\ 63.1 for 2B, 67.0 vs.\ 67.5 for 7B) and matches or exceeds it on image and video tasks. The cost, however, differs greatly: SURE needs UME-R1's full reasoning trace for every query in addition to the discriminative embedding, so it is at best as fast as reasoning, whereas injection is 5.2$\times$ (2B) and 16.3$\times$ (7B) faster. With centering (gray), which, like SURE's score calibration, uses unlabeled statistics of the task's queries and candidates, injection surpasses SURE by 1.9 (2B) and 1.0 points (7B).

\subsubsection{Injection VLM Ablation}
\label{sec:namer vs captioner ablation}

We showed in \S~\ref{sec: cheap inject} how our injection pairs a \emph{namer}, Qwen2.5-VL-7B, which writes short answers, labels and entity names, with a \emph{captioner}, Qwen3-VL-2B, which writes captions and descriptions. To test whether this pairing matters and whether cheaper or older options are also viable, we swap one of the two at a time for UME-R1-2B and UME-R1-7B, keeping prompts, insertion slots and everything else fixed. The results are shown in Table~\ref{tab:helper_swap}, and per-category breakdowns can be found in Supp. \S~3. As namer we try Qwen3-VL-2B, a smaller but newer model, and Qwen2-VL-7B, the very backbone UME-R1-7B is built on; as captioner we try the larger Qwen2.5-VL-7B and the older Qwen2-VL-2B; each model is also tried in the other role, and Qwen2-VL-2B is UME-R1-2B's own backbone.

Short answers from UME-R1-7B's own backbone already match its reasoning on the namer categories (68.4 vs.\ 68.3) without generating a trace, so reasoning adds no more than the backbone can state in a few words. Going beyond reasoning requires a namer that knows more: the default namer adds 0.7 points over reasoning, while the smaller Qwen3-VL-2B falls below it, mostly on knowledge-heavy image QA (68.1 vs.\ 68.9). For captioning, using the default Qwen3-VL-2B improves over reasoning by 0.5 points, whereas all three alternative captioners only match it; a larger captioner is not better, suggesting that what matters is how well the caption describes what is needed for matching, not the size of the model writing it. In all cases the gains track the information the helper provides rather than any reasoning. UME-R1-2B shows the same pattern, and the default pair is the best in every column of this table.

\begin{table}[t]
\centering
\small
\setlength{\tabcolsep}{3pt}
\caption{Swapping one helper at a time (w/o centering), averaged over the tasks each role serves: Naming Tasks (37) and Captioning Tasks (38). $^\ast$: default helper; $^\dagger$: the embedder's own backbone.}
\label{tab:helper_swap}
\begin{tabular}{lcccc}
\toprule
 & \multicolumn{2}{c}{UME-R1-2B} & \multicolumn{2}{c}{UME-R1-7B} \\
\cmidrule(lr){2-3}\cmidrule(lr){4-5}
Helper & Naming & Captioning & Naming & Captioning \\
\midrule
None, Own Reas. & 63.2 & 60.8 & 68.3 & 65.1 \\
\midrule
Qwen2.5-VL-7B & \textbf{64.8}$^\ast$ & 61.3 & \textbf{69.0}$^\ast$ & 65.2 \\
Qwen3-VL-2B & 63.8 & \textbf{61.8}$^\ast$ & 68.1 & \textbf{65.6}$^\ast$ \\
Qwen2-VL-7B & 64.3 & 61.1 & 68.4$^\dagger$ & 64.8$^\dagger$ \\
Qwen2-VL-2B & 63.1$^\dagger$ & 60.6$^\dagger$ & 67.4 & 64.9 \\
\bottomrule
\end{tabular}
\end{table}

\section{Conclusion}

Reasoning embedders retrieve somewhat better than their own no-reasoning readout, but the gain is statistically significant for only three of the five models we tested and mostly comes from Video and Moment Retrieval. Our results suggest that most of that advantage is not explained by the reasoning they perform at test time. Their generated traces are read yet largely redundant: removing the trace costs little on MMEB-V2 and barely changes retrieval even on the reasoning-intensive RMIR benchmark. Much of the remaining gap is a matter of embedding geometry that training-free centering repairs, especially on tasks the models were not trained on, and the information a trace does add can be supplied by a few words from a small VLM, which outperform the model's own reasoning for every model at a fraction of the cost. What these models gain from generative training is thus largely available without generating anything at inference. Our results therefore suggest that skipping test-time reasoning, combined with mean-centering and lightweight text injection when needed, can be a more effective and efficient inference strategy. We hope our findings also motivate further investigation into why generative training improves retrieval even when test-time reasoning offers limited benefit, ultimately leading to a better understanding of where these gains originate.

\paragraph{Limitations} Apart from small LoRA runs with UME-R1's training recipe that reproduce the centering pattern (Supp. \S~9), we study inference-side behavior of released checkpoints, so we cannot isolate which part of generative training (the joint discriminative/generative objective, reasoning supervision or RL, or additional data) produces the gains that persist without a trace. We therefore treat training as a hypothesis consistent with our results, not a demonstrated cause.

{
    \small
    \bibliographystyle{ieeenat_fullname}
    \bibliography{main}
}

\clearpage
\setcounter{section}{0}
\maketitlesupplementary

\section{Per-Category Results}
\label{sec:supp_percat}

Tables~\ref{tab:percat_ume2b}--\ref{tab:percat_twn4b} break the results of Table~2 down by task category for every model. NR = no reasoning, R = reasoning, subscript c = centered, $\Delta$ = R $-$ NR. Bold: centered $\Delta$ smaller than the original $\Delta$, as in Table~2.

\begin{table}[t]
\centering
\small
\setlength{\tabcolsep}{3.5pt}
\caption{Per-category results of UME-R1-2B~\cite{lan2026umer1} before and after centering. Bold: centered $\Delta$ smaller than the original $\Delta$.}
\label{tab:percat_ume2b}
\begin{tabular}{lccccccc}
\toprule
Category & Tasks & NR & R & NR$_c$ & R$_c$ & $\Delta$ & $\Delta_c$ \\
\midrule
Image CLS & 10 & 64.5 & 64.8 & 66.4 & 66.8 & +0.31 & +0.39 \\
Image QA & 10 & 61.2 & 62.5 & 62.6 & 63.5 & +1.30 & \textbf{+0.88} \\
Image Retrieval & 12 & 68.0 & 67.8 & 68.1 & 67.9 & $-$0.14 & $-$0.13 \\
Image Grounding & 4 & 78.4 & 77.5 & 78.9 & 77.9 & $-$0.90 & \textbf{$-$0.98} \\
Video CLS & 5 & 40.0 & 44.1 & 53.0 & 53.5 & +4.10 & \textbf{+0.50} \\
Video QA & 5 & 50.3 & 50.1 & 53.4 & 55.0 & $-$0.21 & +1.61 \\
Video Retrieval & 5 & 28.9 & 32.9 & 34.8 & 36.7 & +4.01 & \textbf{+1.88} \\
Moment Retrieval & 3 & 39.3 & 40.9 & 43.1 & 41.1 & +1.56 & \textbf{$-$2.03} \\
VisDoc & 24 & 67.4 & 67.4 & 69.1 & 69.1 & $-$0.04 & +0.02 \\
\midrule
All & 78 & 60.5 & 61.2 & 63.0 & 63.3 & +0.69 & \textbf{+0.27} \\
\bottomrule
\end{tabular}
\end{table}

\begin{table}[t]
\centering
\small
\setlength{\tabcolsep}{3.5pt}
\caption{Per-category results of UME-R1-7B~\cite{lan2026umer1} before and after centering. Bold: centered $\Delta$ smaller than the original $\Delta$.}
\label{tab:percat_ume7b}
\begin{tabular}{lccccccc}
\toprule
Category & Tasks & NR & R & NR$_c$ & R$_c$ & $\Delta$ & $\Delta_c$ \\
\midrule
Image CLS & 10 & 67.2 & 67.2 & 68.9 & 69.2 & $-$0.02 & +0.30 \\
Image QA & 10 & 67.1 & 68.9 & 68.5 & 70.2 & +1.77 & \textbf{+1.63} \\
Image Retrieval & 12 & 72.2 & 71.9 & 71.9 & 71.3 & $-$0.35 & \textbf{$-$0.54} \\
Image Grounding & 4 & 86.0 & 84.9 & 86.4 & 85.2 & $-$1.17 & \textbf{$-$1.22} \\
Video CLS & 5 & 46.6 & 48.4 & 55.8 & 55.5 & +1.77 & \textbf{$-$0.22} \\
Video QA & 5 & 58.9 & 60.7 & 60.0 & 61.2 & +1.81 & \textbf{+1.16} \\
Video Retrieval & 5 & 12.9 & 38.0 & 34.5 & 39.9 & +25.12 & \textbf{+5.35} \\
Moment Retrieval & 3 & 29.1 & 40.6 & 40.6 & 41.1 & +11.46 & \textbf{+0.47} \\
VisDoc & 24 & 70.1 & 71.0 & 72.6 & 73.0 & +0.90 & \textbf{+0.44} \\
\midrule
All & 78 & 63.0 & 65.7 & 66.6 & 67.3 & +2.67 & \textbf{+0.66} \\
\bottomrule
\end{tabular}
\end{table}

\begin{table}[t]
\centering
\small
\setlength{\tabcolsep}{3.5pt}
\caption{Per-category results of PLUME-2B~\cite{he2026plume} before and after centering. Bold: centered $\Delta$ smaller than the original $\Delta$.}
\label{tab:percat_plume2b}
\begin{tabular}{lccccccc}
\toprule
Category & Tasks & NR & R & NR$_c$ & R$_c$ & $\Delta$ & $\Delta_c$ \\
\midrule
Image CLS & 10 & 65.0 & 67.2 & 66.4 & 67.2 & +2.27 & \textbf{+0.76} \\
Image QA & 10 & 59.8 & 59.7 & 61.1 & 60.7 & $-$0.08 & \textbf{$-$0.39} \\
Image Retrieval & 12 & 64.2 & 67.4 & 64.8 & 67.8 & +3.20 & \textbf{+3.00} \\
Image Grounding & 4 & 78.1 & 79.6 & 79.2 & 80.6 & +1.45 & +1.45 \\
Video CLS & 5 & 41.1 & 44.6 & 52.4 & 53.7 & +3.53 & \textbf{+1.25} \\
Video QA & 5 & 47.6 & 52.0 & 50.3 & 52.9 & +4.49 & \textbf{+2.61} \\
Video Retrieval & 5 & 31.7 & 33.3 & 35.0 & 36.3 & +1.61 & \textbf{+1.28} \\
Moment Retrieval & 3 & 44.5 & 39.7 & 45.4 & 41.4 & $-$4.77 & $-$4.04 \\
VisDoc & 24 & 64.5 & 65.5 & 67.5 & 68.4 & +0.99 & \textbf{+0.91} \\
\midrule
All & 78 & 59.1 & 60.7 & 61.7 & 62.7 & +1.59 & \textbf{+1.04} \\
\bottomrule
\end{tabular}
\end{table}

\begin{table}[t]
\centering
\small
\setlength{\tabcolsep}{3.5pt}
\caption{Per-category results of RIME-2B~\cite{wu2026rime} before and after centering. Bold: centered $\Delta$ smaller than the original $\Delta$.}
\label{tab:percat_rime2b}
\begin{tabular}{lccccccc}
\toprule
Category & Tasks & NR & R & NR$_c$ & R$_c$ & $\Delta$ & $\Delta_c$ \\
\midrule
Image CLS & 10 & 66.4 & 66.8 & 66.7 & 66.6 & +0.38 & \textbf{$-$0.09} \\
Image QA & 10 & 63.9 & 64.3 & 65.4 & 65.3 & +0.42 & \textbf{$-$0.07} \\
Image Retrieval & 12 & 69.9 & 70.1 & 69.8 & 70.1 & +0.21 & +0.30 \\
Image Grounding & 4 & 82.9 & 81.7 & 83.0 & 81.6 & $-$1.27 & \textbf{$-$1.35} \\
Video CLS & 5 & 47.4 & 48.7 & 54.7 & 55.1 & +1.30 & \textbf{+0.35} \\
Video QA & 5 & 52.0 & 50.9 & 52.3 & 51.5 & $-$1.11 & $-$0.80 \\
Video Retrieval & 5 & 33.6 & 33.8 & 36.9 & 36.8 & +0.15 & \textbf{$-$0.11} \\
Moment Retrieval & 3 & 37.9 & 37.8 & 39.8 & 39.9 & $-$0.10 & +0.10 \\
VisDoc & 24 & 71.4 & 72.1 & 71.9 & 72.3 & +0.70 & \textbf{+0.44} \\
\midrule
All & 78 & 63.7 & 64.0 & 64.8 & 64.9 & +0.30 & \textbf{+0.06} \\
\bottomrule
\end{tabular}
\end{table}

\begin{table}[t]
\centering
\small
\setlength{\tabcolsep}{3.5pt}
\caption{Per-category results of TWN-4B~\cite{zhang2026thinkwhenneeded} before and after centering. Bold: centered $\Delta$ smaller than the original $\Delta$.}
\label{tab:percat_twn4b}
\begin{tabular}{lccccccc}
\toprule
Category & Tasks & NR & R & NR$_c$ & R$_c$ & $\Delta$ & $\Delta_c$ \\
\midrule
Image CLS & 10 & 66.2 & 66.4 & 66.4 & 66.1 & +0.18 & \textbf{$-$0.30} \\
Image QA & 10 & 67.6 & 68.7 & 68.2 & 69.5 & +1.13 & +1.30 \\
Image Retrieval & 12 & 67.6 & 67.2 & 68.3 & 67.9 & $-$0.33 & \textbf{$-$0.43} \\
Image Grounding & 4 & 85.9 & 84.7 & 86.5 & 85.5 & $-$1.20 & $-$1.02 \\
Video CLS & 5 & 42.4 & 45.9 & 53.8 & 55.2 & +3.57 & \textbf{+1.39} \\
Video QA & 5 & 57.8 & 59.3 & 58.5 & 59.4 & +1.50 & \textbf{+0.94} \\
Video Retrieval & 5 & 33.0 & 33.4 & 36.9 & 37.1 & +0.34 & \textbf{+0.17} \\
Moment Retrieval & 3 & 34.6 & 34.6 & 37.5 & 38.2 & +0.02 & +0.70 \\
VisDoc & 24 & 74.6 & 75.1 & 75.1 & 75.6 & +0.52 & \textbf{+0.41} \\
\midrule
All & 78 & 64.8 & 65.3 & 66.3 & 66.7 & +0.56 & \textbf{+0.32} \\
\bottomrule
\end{tabular}
\end{table}

\section{Knowledge Injection for Every Model}
\label{sec:supp_know}

Tables~\ref{tab:know_ume2b}--\ref{tab:know_twn4b} repeat Table~5 for the other four reasoning embedders, with the same helper texts and protocol. NR and R as in \S~\ref{sec:supp_percat}; Cheap = cheap text. Speedup: measured single-query latency of the model's own reasoning over the cheap pipeline's, per category.

\begin{table}[t]
\centering
\small
\setlength{\tabcolsep}{3pt}
\caption{Replacing the trace with non-reasoning text using UME-R1-2B~\cite{lan2026umer1} on all 78 MMEB-V2 tasks, as in Table~5. Inj.: injection; Inj.$_c$: injection with centering. Bold: best; underlined: second best (uncentered columns).}
\label{tab:know_ume2b}
\begin{tabular}{lcccccc}
\toprule
Category & Tasks & NR & R & Inj. & Inj.$_c$ & Speedup \\
\midrule
Image CLS               & 10 & 64.5 & \underline{64.8} & \textbf{65.1} & 67.4 & 3$\times$ \\
Image Retrieval         & 12 & \textbf{68.0} & 67.8 & \textbf{68.0} & 68.1 & 6$\times$ \\
Image QA                & 10 & 61.2 & \underline{62.5} & \textbf{65.1} & 66.6 & 3$\times$ \\
Image Grounding         & 4 & \underline{78.4} & 77.5 & \textbf{79.0} & 79.2 & 7$\times$ \\
Video CLS               & 5 & 40.0 & \underline{44.1} & \textbf{45.9} & 54.7 & 4$\times$ \\
Video QA                & 5 & \underline{50.3} & 50.1 & \textbf{55.6} & 59.3 & 5$\times$ \\
Video Retrieval         & 5 & 28.9 & \underline{32.9} & \textbf{34.5} & 39.1 & 7$\times$ \\
Moment Retrieval        & 3 & 39.3 & \underline{40.9} & \textbf{49.5} & 50.2 & 111$\times$ \\
VisDoc                  & 24 & \underline{67.4} & \underline{67.4} & \textbf{67.9} & 69.7 & 37$\times$ \\
\midrule
All (w/o MR)            & 75 & 61.3 & \underline{62.0} & \textbf{63.2} & 65.5 & 5$\times$ \\
All                     & 78 & 60.5 & \underline{61.2} & \textbf{62.7} & 64.9 & 5$\times$ \\
\bottomrule
\end{tabular}
\end{table}

\begin{table}[t]
\centering
\small
\setlength{\tabcolsep}{3pt}
\caption{Replacing the trace with non-reasoning text using PLUME-2B~\cite{he2026plume} on all 78 MMEB-V2 tasks, as in Table~5. Inj.: injection; Inj.$_c$: injection with centering. Bold: best; underlined: second best (uncentered columns). Text goes into PLUME's thinking span with its latent steps switched off; the side without text keeps its latent reasoning.}
\label{tab:know_plume2b}
\begin{tabular}{lcccccc}
\toprule
Category & Tasks & NR & R & Inj. & Inj.$_c$ & Speedup \\
\midrule
Image CLS               & 10 & 65.0 & \underline{67.2} & \textbf{68.0} & 67.9 & 1$\times$ \\
Image Retrieval         & 12 & 64.2 & \underline{67.4} & \textbf{68.0} & 68.1 & 1$\times$ \\
Image QA                & 10 & \underline{59.8} & 59.7 & \textbf{65.9} & 66.8 & 1$\times$ \\
Image Grounding         & 4 & 78.1 & \underline{79.6} & \textbf{81.6} & 82.0 & 1$\times$ \\
Video CLS               & 5 & 41.1 & \underline{44.6} & \textbf{49.1} & 54.6 & 1$\times$ \\
Video QA                & 5 & 47.6 & \underline{52.0} & \textbf{56.6} & 57.2 & 1$\times$ \\
Video Retrieval         & 5 & 31.7 & \underline{33.3} & \textbf{35.3} & 38.0 & 1$\times$ \\
Moment Retrieval        & 3 & \underline{44.5} & 39.7 & \textbf{49.2} & 51.2 & 3$\times$ \\
VisDoc                  & 24 & 64.5 & \underline{65.5} & \textbf{66.6} & 68.4 & 3$\times$ \\
\midrule
All (w/o MR)            & 75 & 59.7 & \underline{61.6} & \textbf{63.8} & 65.1 & 1$\times$ \\
All                     & 78 & 59.1 & \underline{60.7} & \textbf{63.2} & 64.6 & 1$\times$ \\
\bottomrule
\end{tabular}
\end{table}

\begin{table}[t]
\centering
\small
\setlength{\tabcolsep}{3pt}
\caption{Replacing the trace with non-reasoning text using RIME-2B~\cite{wu2026rime} on all 78 MMEB-V2 tasks, as in Table~5. Inj.: injection; Inj.$_c$: injection with centering. Bold: best; underlined: second best (uncentered columns). All text goes into RIME's thinking span.}
\label{tab:know_rime2b}
\begin{tabular}{lcccccc}
\toprule
Category & Tasks & NR & R & Inj. & Inj.$_c$ & Speedup \\
\midrule
Image CLS               & 10 & 66.4 & \underline{66.8} & \textbf{67.8} & 68.0 & 2$\times$ \\
Image Retrieval         & 12 & \underline{69.9} & \textbf{70.1} & 69.6 & 69.6 & 3$\times$ \\
Image QA                & 10 & 63.9 & \underline{64.3} & \textbf{69.6} & 70.7 & 2$\times$ \\
Image Grounding         & 4 & \underline{82.9} & 81.7 & \textbf{83.8} & 84.0 & 3$\times$ \\
Video CLS               & 5 & 47.4 & \underline{48.7} & \textbf{50.8} & 55.1 & 2$\times$ \\
Video QA                & 5 & \underline{52.0} & 50.9 & \textbf{59.9} & 60.1 & 2$\times$ \\
Video Retrieval         & 5 & 33.6 & \underline{33.8} & \textbf{35.9} & 38.8 & 4$\times$ \\
Moment Retrieval        & 3 & \underline{37.9} & 37.8 & \textbf{47.8} & 49.6 & 62$\times$ \\
VisDoc                  & 24 & 71.4 & \textbf{72.1} & \underline{71.6} & 72.3 & 35$\times$ \\
\midrule
All (w/o MR)            & 75 & 64.7 & \underline{65.0} & \textbf{66.6} & 67.5 & 2$\times$ \\
All                     & 78 & 63.7 & \underline{64.0} & \textbf{65.9} & 66.8 & 3$\times$ \\
\bottomrule
\end{tabular}
\end{table}

\begin{table}[t]
\centering
\small
\setlength{\tabcolsep}{3pt}
\caption{Replacing the trace with non-reasoning text using TWN-4B~\cite{zhang2026thinkwhenneeded} on all 78 MMEB-V2 tasks, as in Table~5. Inj.: injection; Inj.$_c$: injection with centering. Bold: best; underlined: second best (uncentered columns).}
\label{tab:know_twn4b}
\begin{tabular}{lcccccc}
\toprule
Category & Tasks & NR & R & Inj. & Inj.$_c$ & Speedup \\
\midrule
Image CLS               & 10 & 66.2 & \underline{66.4} & \textbf{66.8} & 66.4 & 2$\times$ \\
Image Retrieval         & 12 & \underline{67.6} & 67.2 & \textbf{68.3} & 68.7 & 2$\times$ \\
Image QA                & 10 & 67.6 & \underline{68.7} & \textbf{70.2} & 71.2 & 3$\times$ \\
Image Grounding         & 4 & \textbf{85.9} & 84.7 & \underline{85.2} & 86.3 & 5$\times$ \\
Video CLS               & 5 & 42.4 & \textbf{45.9} & \underline{44.8} & 53.4 & 3$\times$ \\
Video QA                & 5 & 57.8 & \underline{59.3} & \textbf{60.4} & 61.1 & 4$\times$ \\
Video Retrieval         & 5 & 33.0 & \textbf{33.4} & \underline{33.3} & 37.0 & 1$\times$ \\
Moment Retrieval        & 3 & \underline{34.6} & \underline{34.6} & \textbf{48.6} & 50.5 & 10$\times$ \\
VisDoc                  & 24 & 74.6 & \textbf{75.1} & \underline{74.7} & 75.2 & 4$\times$ \\
\midrule
All (w/o MR)            & 75 & 66.0 & \underline{66.6} & \textbf{66.9} & 68.1 & 3$\times$ \\
All                     & 78 & 64.8 & \underline{65.3} & \textbf{66.2} & 67.4 & 3$\times$ \\
\bottomrule
\end{tabular}
\end{table}

\section{Injection VLM Ablation per Category}
\label{sec:supp_helper_swap}

Tables~\ref{tab:helper_swap_7b} and~\ref{tab:helper_swap_2b} give the per-category results behind Table~8 (\S~5.3.2).

\begin{table*}[t]
\centering
\footnotesize
\setlength{\tabcolsep}{2.5pt}
\caption{Swapping one helper at a time for UME-R1-7B (w/o centering). Namer: Qwen3-VL-2B (Q3-2B), Qwen2-VL-7B (Q2-7B) or Qwen2-VL-2B (Q2-2B); captioner: Qwen2.5-VL-7B (Q2.5-7B), Qwen2-VL-2B (Q2-2B) or Qwen2-VL-7B (Q2-7B). Q2-7B is UME-R1-7B's own backbone. Each swap is evaluated on the categories its helper serves. Bold: best per row.}
\label{tab:helper_swap_7b}
\resizebox{0.7\linewidth}{!}{%
\begin{tabular}{lcccccccc}
\toprule
 & & & \multicolumn{3}{c}{Namer} & \multicolumn{3}{c}{Captioner} \\
\cmidrule(lr){4-6}\cmidrule(lr){7-9}
Category & Reas. & Default & Q3-2B & Q2-7B & Q2-2B & Q2.5-7B & Q2-2B & Q2-7B \\
\midrule
Image CLS (10) & 67.2 & \textbf{67.7} & 67.5 & 67.0 & 67.2 & -- & -- & -- \\
Image Retrieval (12) & 71.9 & \textbf{72.1} & 71.5 & 71.7 & 71.6 & -- & -- & -- \\
Image QA (10) & 68.9 & \textbf{70.3} & 68.1 & 69.0 & 66.2 & -- & -- & -- \\
Video QA (5) & 60.7 & 61.8 & 61.1 & \textbf{62.0} & 60.1 & -- & -- & -- \\
\midrule
Naming Tasks (37) & 68.3 & \textbf{69.0} & 68.1 & 68.4 & 67.4 & -- & -- & -- \\
\midrule\midrule
Image Grounding (4) & 84.8 & \textbf{86.5} & -- & -- & -- & 85.6 & 85.8 & 85.5 \\
Video CLS (5) & 48.4 & \textbf{50.9} & -- & -- & -- & 48.8 & 48.1 & 49.3 \\
Video Retrieval (5) & 38.0 & \textbf{38.9} & -- & -- & -- & 37.4 & 38.2 & 38.2 \\
VisDoc (24) & 71.0 & 70.8 & -- & -- & -- & \textbf{71.1} & 70.4 & 70.1 \\
\midrule
Captioning Tasks (38) & 65.1 & \textbf{65.6} & -- & -- & -- & 65.2 & 64.9 & 64.8 \\
\bottomrule
\end{tabular}}
\end{table*}

\begin{table*}[t]
\centering
\footnotesize
\setlength{\tabcolsep}{2.5pt}
\caption{Swapping one helper at a time for UME-R1-2B (w/o centering). Namer: Qwen3-VL-2B (Q3-2B), Qwen2-VL-7B (Q2-7B) or Qwen2-VL-2B (Q2-2B); captioner: Qwen2.5-VL-7B (Q2.5-7B), Qwen2-VL-2B (Q2-2B) or Qwen2-VL-7B (Q2-7B). Q2-2B is UME-R1-2B's own backbone. Each swap is evaluated on the categories its helper serves. Bold: best per row.}
\label{tab:helper_swap_2b}
\resizebox{0.7\linewidth}{!}{%
\begin{tabular}{lcccccccc}
\toprule
 & & & \multicolumn{3}{c}{Namer} & \multicolumn{3}{c}{Captioner} \\
\cmidrule(lr){4-6}\cmidrule(lr){7-9}
Category & Reas. & Default & Q3-2B & Q2-7B & Q2-2B & Q2.5-7B & Q2-2B & Q2-7B \\
\midrule
Image CLS (10) & 64.8 & \textbf{65.1} & 64.9 & 64.8 & 64.5 & -- & -- & -- \\
Image Retrieval (12) & 67.8 & \textbf{68.0} & 67.2 & 67.6 & 67.4 & -- & -- & -- \\
Image QA (10) & 62.5 & \textbf{65.1} & 63.1 & 64.2 & 61.3 & -- & -- & -- \\
Video QA (5) & 50.1 & \textbf{55.6} & 54.6 & 55.3 & 53.4 & -- & -- & -- \\
\midrule
Naming Tasks (37) & 63.2 & \textbf{64.8} & 63.8 & 64.3 & 63.1 & -- & -- & -- \\
\midrule\midrule
Image Grounding (4) & 77.5 & \textbf{79.0} & -- & -- & -- & 78.3 & 77.5 & 78.3 \\
Video CLS (5) & 44.1 & \textbf{45.9} & -- & -- & -- & 44.3 & 43.7 & 45.5 \\
Video Retrieval (5) & 32.9 & \textbf{34.5} & -- & -- & -- & 32.7 & 31.8 & 32.6 \\
VisDoc (24) & 67.4 & \textbf{67.9} & -- & -- & -- & \textbf{67.9} & 67.2 & 67.4 \\
\midrule
Captioning Tasks (38) & 60.8 & \textbf{61.8} & -- & -- & -- & 61.3 & 60.6 & 61.1 \\
\bottomrule
\end{tabular}}
\end{table*}

\section{Helper Prompts}
\label{sec:supp_prompts}
All helper text is generated greedily with vLLM. The namer, Qwen2.5-VL-7B$^\dagger$, gives short answers; the captioner, Qwen3-VL-2B$^\star$, gives captions and target descriptions. $\langle$instruction$\rangle$, $\langle$question$\rangle$ and $\langle$query$\rangle$ are the MMEB-V2 query's own text. The query image or video (8 frames) is passed with every prompt, except for video retrieval, whose queries are text only.

\vspace{-1em}
\paragraph{Short answers (namer$^\dagger$).} Every prompt ends with \texttt{Then rate from 0 to 100 how confident you are that it is correct. Answer exactly as: phrase: ... \textbar{} confidence: ...} (names: \texttt{... that this name is correct. Answer exactly as: name: ... \textbar{} confidence: ...}). Only the phrase is injected.
\begin{itemize}
\item Image classification (incl.\ HatefulMemes): \texttt{Task: "$\langle$instruction$\rangle$" What is the most specific name or short phrase for this image that fits the task?}
\item Image QA: \texttt{$\langle$question$\rangle$ Answer the question about this image with a short phrase (at most 5 words).}
\item Video QA: \texttt{$\langle$question$\rangle$ Answer with the text of the correct option only.}
\item Image retrieval, image queries: \texttt{What is the core subject of this image? Give its specific proper name (the particular place, building, species, product, artwork or person), not a general category.}
\item Image retrieval, text queries: \texttt{Question: $\langle$question$\rangle$ What specific entity is this question about? Give its proper name, not a general category.}
\end{itemize}

\vspace{-1em}
\paragraph{Query captions and target descriptions (captioner$^\star$).}
\begin{itemize}
\item Video classification: \texttt{Task: "$\langle$instruction$\rangle$" Describe the content of this video that matters for this task. Use at most 30 words.}
\item Image grounding: \texttt{Task: "$\langle$instruction$\rangle$" Describe the target object's appearance and position (color, shape, where it is) in at most 10 words.}
\item Video retrieval: \texttt{Search query: $\langle$query$\rangle$ Rewrite this video search query in more detail, describing what the matching video would show. Use at most 60 words. Answer with the rewritten query only.}
\end{itemize}

\vspace{-1em}
\paragraph{Corpus captions (captioner$^\star$, built at indexing time).} \texttt{Describe the most important content of this $\langle$kind$\rangle$ that would help someone find it with a text search. Use at most $\langle$n$\rangle$ words.}, with ($\langle$kind$\rangle$, $\langle$n$\rangle$) = (image, 10) for grounding crops, (video, 60) for video-retrieval candidates and (document page, 30) for VisDoc pages.

\vspace{-1em}
\paragraph{Insertion into the embedder.} Short answers are wrapped in one fixed sentence in the thinking span: \texttt{I received information from another VLM that the most useful information for this query is $\langle$label$\rangle$, so I will now give my query embedding based on this information and the rest of the input.} QA answers use \texttt{the most likely answer is $\langle$answer$\rangle$} and names \texttt{the core subject of this query is $\langle$name$\rangle$} in the same sentence. Descriptions and captions are inserted as they are, in the answer span for UME-R1 and TWN and in the thinking span for RIME and PLUME.

\section{Empty Trace for Every Model}
\label{sec:supp_empty}
Table~\ref{tab:empty_all} extends the empty-trace rows of Table~7 to all 78 MMEB-V2 tasks and to RIME-2B and TWN-4B. For PLUME-2B, which reasons in latent steps, the analogue is switching off its latent steps; on the 12 image-retrieval tasks, this changes Hit@1 by only $-$0.03 points on average (at most 0.4 per task). Removing the whole trace costs only 0.4--0.7 points for every model; only for UME-R1-7B does the empty trace also recover most of the reasoning gain.

\begin{table}[t]
\centering
\small
\setlength{\tabcolsep}{4pt}
\caption{The generative readout after an empty trace, compared with no reasoning and the model's own reasoning, on all 78 MMEB-V2 tasks (w/o centering; Hit@1, NDCG@5 for VisDoc).}
\label{tab:empty_all}
\begin{tabular}{lcccc}
\toprule
 & Image & Video & VisDoc & All \\
\midrule
\multicolumn{5}{l}{\textit{UME-R1-2B~\cite{lan2026umer1}}} \\
\quad No Reas. & 66.3 & 39.7 & 67.4 & 60.5 \\
\quad Empty Trace & 65.6 & 41.3 & 67.2 & 60.5 \\
\quad Reasoning & 66.6 & 42.1 & 67.4 & 61.2 \\
\midrule
\multicolumn{5}{l}{\textit{UME-R1-7B~\cite{lan2026umer1}}} \\
\quad No Reas. & 70.9 & 37.8 & 70.1 & 63.0 \\
\quad Empty Trace & 70.5 & 46.9 & 71.3 & 65.3 \\
\quad Reasoning & 71.2 & 47.6 & 71.0 & 65.7 \\
\midrule
\multicolumn{5}{l}{\textit{RIME-2B~\cite{wu2026rime}}} \\
\quad No Reas. & 68.7 & 43.3 & 71.4 & 63.7 \\
\quad Empty Trace & 68.6 & 43.3 & 70.7 & 63.4 \\
\quad Reasoning & 68.9 & 43.4 & 72.1 & 64.0 \\
\midrule
\multicolumn{5}{l}{\textit{TWN-4B~\cite{zhang2026thinkwhenneeded}}} \\
\quad No Reas. & 69.2 & 42.8 & 74.6 & 64.8 \\
\quad Empty Trace & 69.2 & 42.9 & 74.7 & 64.8 \\
\quad Reasoning & 69.3 & 44.3 & 75.1 & 65.3 \\
\bottomrule
\end{tabular}
\end{table}

\section{Centering: Geometry and Alternatives}
\label{sec:supp_geometry}
This section measures the geometry that centering removes and compares centering with standard alternatives. Table~\ref{tab:geo} reports, per task and averaged over tasks, the mean pairwise cosine of the queries and of the candidates (anisotropy) and the hubness of the candidates (skewness of how often each candidate appears among the top 10 of a query, on the 32 tasks with one global candidate pool). The reasoning embedders are consistently more hub-prone than the non-reasoning embedders, and UME-R1 and PLUME are also clearly more anisotropic; RIME-2B and TWN-4B, whose reasoning gains change least under centering, are about as anisotropic as the non-reasoning embedders. Within each reasoning embedder, tasks with more anisotropic embeddings gain more from centering, which is not the case for the non-reasoning embedders. The extreme case is UME-R1-7B's no-reasoning readout on video retrieval: on DiDeMo, MSR-VTT and YouCook2 its queries have a mean pairwise cosine of 0.98, 0.96 and 0.95 and its candidates a hubness skew of 10--19, and centering lifts Hit@1 from 0.6, 3.4 and 1.2 to 31.8, 34.3 and 16.5.

Table~\ref{tab:geo_alt} compares centering with all-but-the-top (centering plus removing the top $d/100$ principal directions of each side), shrinkage whitening (per side, Ledoit--Wolf shrinkage) and CSLS ($k=10$). All-but-the-top and whitening lower accuracy for every model, including the non-reasoning embedders, as they also remove directions that carry the task signal. CSLS improves the reasoning embedders, but less than centering, and leaves their reasoning gap almost unchanged except for RIME-2B. Centering is the only one of these remedies that both improves accuracy and shrinks the reasoning gap.

Finally, although centering shrinks the overall reasoning gap for every model, the gap can grow within individual categories (Tables~\ref{tab:percat_ume2b}--\ref{tab:percat_twn4b}); e.g., for UME-R1-2B it grows from $-$0.21 to +1.61 on video QA, and on moment retrieval it flips from +1.56 to $-$2.03, i.e., after centering, reasoning hurts there.

\begin{table*}[t]
\centering
\small
\setlength{\tabcolsep}{3pt}
\caption{Geometry of the original embeddings (task macro over all 78 MMEB-V2 tasks). Cos: mean pairwise cosine of queries / candidates (about 0 after centering by construction). Hub: hubness skew of the candidates, original $\rightarrow$ centered (32 global-pool tasks). $\rho$: Spearman correlation over tasks between the query cosine and the accuracy gain from centering; $^\ast$: $p<0.05$. NR: no-reasoning readout; R: reasoning readout.}
\label{tab:geo}
\begin{tabular}{llcccc}
\toprule
Model & Readout & Query cos & Cand. cos & Hub & $\rho$ \\
\midrule
UME-R1-2B & NR & 0.35 & 0.36 & 2.86 $\rightarrow$ 1.33 & +0.43$^\ast$ \\
 & R & 0.34 & 0.30 & 4.08 $\rightarrow$ 1.31 & +0.44$^\ast$ \\
UME-R1-7B & NR & 0.40 & 0.43 & 3.98 $\rightarrow$ 1.67 & +0.28$^\ast$ \\
 & R & 0.36 & 0.32 & 3.31 $\rightarrow$ 1.45 & +0.24$^\ast$ \\
PLUME-2B & NR & 0.59 & 0.61 & 3.81 $\rightarrow$ 1.56 & +0.35$^\ast$ \\
 & R & 0.55 & 0.56 & 4.51 $\rightarrow$ 1.48 & +0.21 \\
RIME-2B & NR & 0.28 & 0.27 & 3.82 $\rightarrow$ 1.33 & +0.22$^\ast$ \\
 & R & 0.29 & 0.28 & 2.47 $\rightarrow$ 1.28 & +0.14 \\
TWN-4B & NR & 0.29 & 0.30 & 2.53 $\rightarrow$ 1.37 & +0.26$^\ast$ \\
 & R & 0.29 & 0.30 & 2.40 $\rightarrow$ 1.36 & +0.09 \\
\midrule
VLM2Vec-V2.0 & -- & 0.29 & 0.32 & 2.21 $\rightarrow$ 1.31 & +0.05 \\
Qwen3-VL-Embedding-2B & -- & 0.28 & 0.30 & 1.83 $\rightarrow$ 1.20 & $-$0.18 \\
Qwen3-VL-Embedding-8B & -- & 0.22 & 0.23 & 1.77 $\rightarrow$ 1.13 & $-$0.11 \\
\bottomrule
\end{tabular}
\end{table*}

\begin{table*}[t]
\centering
\small
\setlength{\tabcolsep}{5pt}
\caption{Centering versus standard alternatives on all 78 MMEB-V2 tasks (Hit@1, NDCG@5 for VisDoc). Reasoning embedders: accuracy of the reasoning readout (reasoning gap = reasoning $-$ no-reasoning readout); non-reasoning embedders: their single readout. Means are taken over all queries and candidates of each task, so values can differ from Table~2 by 0.01. Bold: best accuracy per row.}
\label{tab:geo_alt}
\begin{tabular}{lccccc}
\toprule
Model & Original & Centering & All-but-the-top & Shrinkage whitening & CSLS \\
\midrule
UME-R1-2B & 61.2 (+0.69) & \textbf{63.3 (+0.28)} & 55.4 (+0.49) & 57.7 (+0.40) & 62.8 (+0.65) \\
UME-R1-7B & 65.7 (+2.67) & \textbf{67.3 (+0.66)} & 55.7 (+1.04) & 61.8 (+0.76) & 66.9 (+2.41) \\
PLUME-2B & 60.7 (+1.59) & \textbf{62.7 (+1.04)} & 54.9 (+0.95) & 57.4 (+1.20) & 62.6 (+1.56) \\
RIME-2B & 64.0 (+0.30) & \textbf{64.9 (+0.06)} & 56.8 (+0.43) & 58.9 (+0.40) & 64.7 ($-$0.08) \\
TWN-4B & 65.3 (+0.56) & \textbf{66.7 (+0.33)} & 56.6 (+1.08) & 61.9 (+0.81) & 66.1 (+0.43) \\
\midrule
VLM2Vec-V2.0 & 59.3 & 59.7 & 51.0 & 51.2 & \textbf{60.0} \\
Qwen3-VL-Embedding-2B & \textbf{72.2} & 71.6 & 60.1 & 64.2 & 71.5 \\
Qwen3-VL-Embedding-8B & \textbf{76.7} & 75.9 & 60.0 & 68.6 & 75.8 \\
\bottomrule
\end{tabular}
\end{table*}

\section{Centering with Different Means}
\label{sec:supp_cmean}
Table~\ref{tab:cmean} compares our centering, which subtracts the query mean from the queries and the candidate-pool mean from the candidates, with variants that use no query statistics or one shared mean, on all 78 MMEB-V2 tasks. Centering both sides with the corpus mean lowers accuracy below the original embeddings for every reasoning embedder (by 0.2--1.0 points, and by 1.7--2.8 points relative to separate means) and widens the reasoning gap for every model; one mean pooled over queries and candidates helps little. Centering only the queries recovers 22--76\% of the gain of separate means, while centering only the candidates hurts every reasoning embedder compared to reasoning. Queries and candidates thus occupy different regions of the embedding space and each side has to be centered with its own mean; as shown in \S~5.1.2, 25--50 queries suffice to estimate the query mean.

\begin{table*}[t]
\centering
\small
\setlength{\tabcolsep}{4pt}
\caption{Centering with different means on all 78 MMEB-V2 tasks (Hit@1, NDCG@5 for VisDoc). Reasoning embedders: accuracy of the reasoning readout (reasoning gap = reasoning $-$ no-reasoning readout); non-reasoning embedders: their single readout. Bold: best accuracy per row. Separate means: queries minus the query mean and candidates minus the candidate-pool mean (ours, as in Table~2).}
\label{tab:cmean}
\begin{tabular}{lcccccc}
\toprule
Model & Original & Separate means & Corpus mean only & One pooled mean & Queries only & Candidates only \\
\midrule
UME-R1-2B & 61.2 (+0.69) & \textbf{63.3 (+0.28)} & 60.5 (+1.79) & 61.8 (+1.72) & 62.8 (+0.87) & 60.6 (+0.53) \\
UME-R1-7B & 65.7 (+2.67) & \textbf{67.3 (+0.66)} & 65.2 (+3.80) & 66.0 (+3.24) & 66.9 (+1.74) & 65.1 (+2.07) \\
PLUME-2B & 60.7 (+1.59) & \textbf{62.7 (+1.04)} & 60.5 (+1.82) & 61.2 (+1.47) & 61.4 (+1.02) & 59.0 (+2.18) \\
RIME-2B & 64.0 (+0.30) & \textbf{64.9 (+0.06)} & 63.2 (+0.35) & 64.0 (+0.24) & 64.2 ($-$0.02) & 63.4 (+0.30) \\
TWN-4B & 65.3 (+0.56) & \textbf{66.7 (+0.33)} & 64.3 (+0.62) & 65.1 (+0.39) & 66.1 (+0.32) & 64.7 (+0.64) \\
\midrule
VLM2Vec-V2.0 & 59.3 & \textbf{59.7} & 55.7 & 57.5 & 59.0 & 58.8 \\
Qwen3-VL-Embedding-2B & \textbf{72.2} & 71.6 & 71.7 & 71.8 & 70.8 & 71.6 \\
Qwen3-VL-Embedding-8B & \textbf{76.7} & 75.9 & 76.4 & 76.4 & 75.4 & 76.4 \\
\bottomrule
\end{tabular}
\end{table*}

\section{Centering on In- vs.\ Out-of-Distribution Tasks}
\label{sec:supp_indood}
Tables~\ref{tab:indood_ume2b}--\ref{tab:indood_twn4b} split the centering results of Table~2 by MMEB-V2's own labels: for images, the 20 MMEB-V1 datasets with a training split are in-distribution (IND) and the other 16 out-of-distribution (OOD); for visual documents, ViDoSeek and MMLongBench (4 tasks) are OOD and the other 20 are not; MMEB-V2 does not label video tasks, so we report them separately. For four of the five models, centering helps more on OOD than on IND tasks (e.g., UME-R1-2B: 0.87 / 0.79 points on IND vs.\ 2.02 / 2.07 on OOD, no reasoning / reasoning; UME-R1-7B: 1.12 / 0.78 vs.\ 2.20 / 2.30), while PLUME-2B gains similarly on both; video gains the most (UME-R1-2B: 6.74 / 5.06; UME-R1-7B: 10.76 / 2.70). On IND image tasks the gain is close to zero or negative. OOD tasks also have lower original accuracy, but controlling for it barely changes this: in a regression over the image tasks of all five models, OOD tasks gain 1.43 / 1.25 points more (no reasoning / reasoning; $p<0.01$), while original accuracy has no significant effect. The reasoning gap of Table~2 shrinks mainly on video and IND tasks; on OOD image tasks, both readouts gain about equally.

\begin{table}[!htbp]
\centering
\footnotesize
\setlength{\tabcolsep}{2pt}
\caption{Centering on MMEB-V2's IND / OOD tasks and video, UME-R1-2B~\cite{lan2026umer1}. Orig.: original embeddings; $\Delta_c$: centered $-$ original; NR / R: no reasoning / reasoning.}
\label{tab:indood_ume2b}
\begin{tabular}{lccccc}
\toprule
 & & \multicolumn{2}{c}{NR} & \multicolumn{2}{c}{R} \\
\cmidrule(lr){3-4}\cmidrule(lr){5-6}
Category & Tasks & Orig. & $\Delta_c$ & Orig. & $\Delta_c$ \\
\midrule
\multicolumn{6}{l}{\textit{IND}} \\
\quad Image CLS & 5 & 78.3 & +0.42 & 77.9 & +0.72 \\
\quad Image QA & 6 & 63.1 & +0.45 & 64.6 & +0.00 \\
\quad Image Retrieval & 8 & 72.5 & $-$0.35 & 72.4 & $-$0.40 \\
\quad Image Grounding & 1 & 70.2 & $-$0.70 & 69.5 & $-$0.50 \\
\quad VisDoc & 20 & 68.8 & +1.68 & 68.9 & +1.59 \\
\quad All IND & 40 & 69.9 & +0.87 & 70.1 & +0.79 \\
\midrule
\multicolumn{6}{l}{\textit{OOD}} \\
\quad Image CLS & 5 & 50.7 & +3.30 & 51.7 & +3.16 \\
\quad Image QA & 4 & 58.4 & +2.85 & 59.4 & +2.47 \\
\quad Image Retrieval & 4 & 58.9 & +0.97 & 58.7 & +1.10 \\
\quad Image Grounding & 3 & 81.1 & +0.93 & 80.1 & +0.77 \\
\quad VisDoc & 4 & 60.5 & +1.46 & 59.8 & +2.26 \\
\quad All OOD & 20 & 60.4 & +2.02 & 60.5 & +2.07 \\
\midrule
\multicolumn{6}{l}{\textit{Video}} \\
\quad Video CLS & 5 & 40.0 & +12.92 & 44.1 & +9.33 \\
\quad Video QA & 5 & 50.3 & +3.14 & 50.1 & +4.96 \\
\quad Video Retrieval & 5 & 28.9 & +5.96 & 32.9 & +3.81 \\
\quad Moment Retrieval & 3 & 39.3 & +3.76 & 40.9 & +0.17 \\
\quad All Video & 18 & 39.7 & +6.74 & 42.1 & +5.06 \\
\bottomrule
\end{tabular}
\end{table}

\begin{table}[!htbp]
\centering
\footnotesize
\setlength{\tabcolsep}{2pt}
\caption{UME-R1-7B~\cite{lan2026umer1}.}
\label{tab:indood_ume7b}
\begin{tabular}{lccccc}
\toprule
 & & \multicolumn{2}{c}{NR} & \multicolumn{2}{c}{R} \\
\cmidrule(lr){3-4}\cmidrule(lr){5-6}
Category & Tasks & Orig. & $\Delta_c$ & Orig. & $\Delta_c$ \\
\midrule
\multicolumn{6}{l}{\textit{IND}} \\
\quad Image CLS & 5 & 82.4 & $-$0.82 & 82.4 & $-$0.74 \\
\quad Image QA & 6 & 69.4 & +0.43 & 72.1 & +0.30 \\
\quad Image Retrieval & 8 & 75.9 & $-$0.53 & 75.4 & $-$0.44 \\
\quad Image Grounding & 1 & 74.2 & $-$0.20 & 73.7 & $-$0.10 \\
\quad VisDoc & 20 & 71.7 & +2.53 & 72.9 & +1.83 \\
\quad All IND & 40 & 73.6 & +1.12 & 74.5 & +0.78 \\
\midrule
\multicolumn{6}{l}{\textit{OOD}} \\
\quad Image CLS & 5 & 52.0 & +4.12 & 52.0 & +4.68 \\
\quad Image QA & 4 & 63.7 & +2.90 & 64.0 & +2.75 \\
\quad Image Retrieval & 4 & 64.8 & +0.00 & 64.8 & $-$0.75 \\
\quad Image Grounding & 3 & 90.0 & +0.63 & 88.6 & +0.53 \\
\quad VisDoc & 4 & 62.0 & +2.45 & 61.5 & +3.24 \\
\quad All OOD & 20 & 64.6 & +2.20 & 64.4 & +2.30 \\
\midrule
\multicolumn{6}{l}{\textit{Video}} \\
\quad Video CLS & 5 & 46.6 & +9.11 & 48.4 & +7.13 \\
\quad Video QA & 5 & 58.9 & +1.10 & 60.7 & +0.45 \\
\quad Video Retrieval & 5 & 12.9 & +21.61 & 38.0 & +1.84 \\
\quad Moment Retrieval & 3 & 29.1 & +11.51 & 40.6 & +0.52 \\
\quad All Video & 18 & 37.8 & +10.76 & 47.6 & +2.70 \\
\bottomrule
\end{tabular}
\end{table}

\begin{table}[!htbp]
\centering
\footnotesize
\setlength{\tabcolsep}{2pt}
\caption{PLUME-2B~\cite{he2026plume}.}
\label{tab:indood_plume2b}
\begin{tabular}{lccccc}
\toprule
 & & \multicolumn{2}{c}{NR} & \multicolumn{2}{c}{R} \\
\cmidrule(lr){3-4}\cmidrule(lr){5-6}
Category & Tasks & Orig. & $\Delta_c$ & Orig. & $\Delta_c$ \\
\midrule
\multicolumn{6}{l}{\textit{IND}} \\
\quad Image CLS & 5 & 76.4 & +0.88 & 78.4 & $-$0.52 \\
\quad Image QA & 6 & 59.7 & +0.93 & 59.1 & +0.45 \\
\quad Image Retrieval & 8 & 69.1 & +0.38 & 71.5 & +0.34 \\
\quad Image Grounding & 1 & 67.9 & +0.30 & 66.5 & +0.20 \\
\quad VisDoc & 20 & 65.8 & +3.11 & 67.7 & +2.16 \\
\quad All IND & 40 & 66.9 & +1.89 & 68.5 & +1.16 \\
\midrule
\multicolumn{6}{l}{\textit{OOD}} \\
\quad Image CLS & 5 & 53.5 & +1.94 & 56.1 & +0.32 \\
\quad Image QA & 4 & 59.9 & +1.95 & 60.7 & +1.90 \\
\quad Image Retrieval & 4 & 54.4 & +0.95 & 59.3 & +0.42 \\
\quad Image Grounding & 3 & 81.5 & +1.30 & 83.9 & +1.33 \\
\quad VisDoc & 4 & 58.1 & +2.50 & 54.2 & +6.75 \\
\quad All OOD & 20 & 60.1 & +1.76 & 61.5 & +2.09 \\
\midrule
\multicolumn{6}{l}{\textit{Video}} \\
\quad Video CLS & 5 & 41.1 & +11.35 & 44.6 & +9.06 \\
\quad Video QA & 5 & 47.6 & +2.75 & 52.0 & +0.87 \\
\quad Video Retrieval & 5 & 31.7 & +3.26 & 33.3 & +2.93 \\
\quad Moment Retrieval & 3 & 44.5 & +0.92 & 39.7 & +1.65 \\
\quad All Video & 18 & 40.8 & +4.98 & 42.7 & +3.85 \\
\bottomrule
\end{tabular}
\end{table}

\begin{table}[!htbp]
\centering
\footnotesize
\setlength{\tabcolsep}{2pt}
\caption{RIME-2B~\cite{wu2026rime}.}
\label{tab:indood_rime2b}
\begin{tabular}{lccccc}
\toprule
 & & \multicolumn{2}{c}{NR} & \multicolumn{2}{c}{R} \\
\cmidrule(lr){3-4}\cmidrule(lr){5-6}
Category & Tasks & Orig. & $\Delta_c$ & Orig. & $\Delta_c$ \\
\midrule
\multicolumn{6}{l}{\textit{IND}} \\
\quad Image CLS & 5 & 79.5 & $-$0.26 & 79.5 & $-$0.54 \\
\quad Image QA & 6 & 66.1 & +0.37 & 66.0 & $-$0.02 \\
\quad Image Retrieval & 8 & 74.0 & $-$0.36 & 74.5 & $-$0.20 \\
\quad Image Grounding & 1 & 69.1 & +1.10 & 69.3 & +0.20 \\
\quad VisDoc & 20 & 73.0 & +0.44 & 73.8 & +0.13 \\
\quad All IND & 40 & 72.9 & +0.20 & 73.4 & $-$0.04 \\
\midrule
\multicolumn{6}{l}{\textit{OOD}} \\
\quad Image CLS & 5 & 53.4 & +0.84 & 54.1 & +0.18 \\
\quad Image QA & 4 & 60.5 & +3.23 & 61.7 & +2.57 \\
\quad Image Retrieval & 4 & 61.6 & +0.40 & 61.3 & +0.35 \\
\quad Image Grounding & 3 & 87.5 & $-$0.33 & 85.8 & $-$0.13 \\
\quad VisDoc & 4 & 63.4 & +0.70 & 63.7 & +0.75 \\
\quad All OOD & 20 & 63.6 & +1.02 & 63.7 & +0.76 \\
\midrule
\multicolumn{6}{l}{\textit{Video}} \\
\quad Video CLS & 5 & 47.4 & +7.30 & 48.7 & +6.35 \\
\quad Video QA & 5 & 52.0 & +0.26 & 50.9 & +0.56 \\
\quad Video Retrieval & 5 & 33.6 & +3.28 & 33.8 & +3.04 \\
\quad Moment Retrieval & 3 & 37.9 & +1.92 & 37.8 & +2.13 \\
\quad All Video & 18 & 43.3 & +3.33 & 43.4 & +3.12 \\
\bottomrule
\end{tabular}
\end{table}

\begin{table}[!htbp]
\centering
\footnotesize
\setlength{\tabcolsep}{2pt}
\caption{TWN-4B~\cite{zhang2026thinkwhenneeded}.}
\label{tab:indood_twn4b}
\begin{tabular}{lccccc}
\toprule
 & & \multicolumn{2}{c}{NR} & \multicolumn{2}{c}{R} \\
\cmidrule(lr){3-4}\cmidrule(lr){5-6}
Category & Tasks & Orig. & $\Delta_c$ & Orig. & $\Delta_c$ \\
\midrule
\multicolumn{6}{l}{\textit{IND}} \\
\quad Image CLS & 5 & 75.5 & $-$0.24 & 76.1 & $-$0.48 \\
\quad Image QA & 6 & 69.2 & $-$0.05 & 71.4 & +0.47 \\
\quad Image Retrieval & 8 & 72.6 & +0.34 & 72.2 & +0.20 \\
\quad Image Grounding & 1 & 76.6 & +0.40 & 76.5 & +0.30 \\
\quad VisDoc & 20 & 76.3 & +0.46 & 76.7 & +0.37 \\
\quad All IND & 40 & 74.4 & +0.27 & 74.9 & +0.24 \\
\midrule
\multicolumn{6}{l}{\textit{OOD}} \\
\quad Image CLS & 5 & 57.0 & +0.54 & 56.7 & $-$0.18 \\
\quad Image QA & 4 & 65.1 & +1.72 & 64.6 & +1.38 \\
\quad Image Retrieval & 4 & 57.5 & +1.68 & 57.3 & +1.65 \\
\quad Image Grounding & 3 & 89.0 & +0.67 & 87.5 & +0.93 \\
\quad VisDoc & 4 & 66.3 & +0.89 & 67.2 & +0.72 \\
\quad All OOD & 20 & 65.4 & +1.09 & 65.1 & +0.84 \\
\midrule
\multicolumn{6}{l}{\textit{Video}} \\
\quad Video CLS & 5 & 42.4 & +11.43 & 45.9 & +9.25 \\
\quad Video QA & 5 & 57.8 & +0.70 & 59.3 & +0.13 \\
\quad Video Retrieval & 5 & 33.0 & +3.83 & 33.4 & +3.66 \\
\quad Moment Retrieval & 3 & 34.6 & +2.96 & 34.6 & +3.64 \\
\quad All Video & 18 & 42.8 & +4.93 & 44.3 & +4.23 \\
\bottomrule
\end{tabular}
\end{table}

\section{Why Centering Helps More on Unseen Tasks}
\label{sec:supp_mech}
\begin{figure*}[t]
\centering
\includegraphics[width=\textwidth]{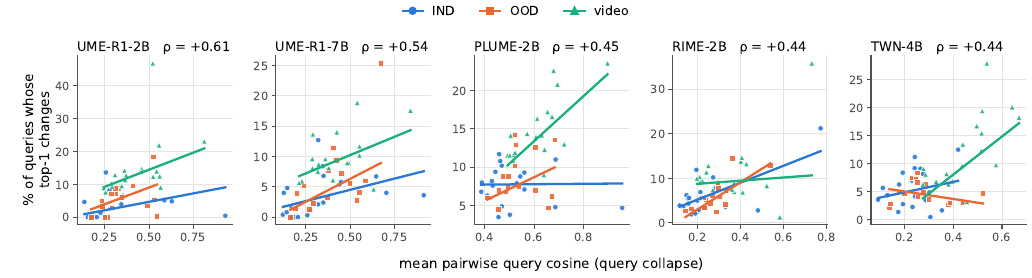}
\caption{Query collapse vs.\ share of queries whose top-1 changes under query centering (reasoning readout, Hit@1 tasks; one dot per task). Lines: regression fits per group; $\rho$: Spearman over all tasks. The no-reasoning readout and the non-reasoning embedders show the same trend (Spearman +0.50 to +0.68).}
\label{fig:cos_flip}
\end{figure*}

This section explains the pattern of \S~\ref{sec:supp_indood}. For unit-length query and candidate embeddings $\hat q$, $\hat c$ of a task with mean query $u$, every score splits into a query-specific part and a fixed per-candidate \emph{offset}:
$\hat q\cdot\hat c = (\hat q-u)\cdot\hat c + b(c)$, with $b(c)=u\cdot\hat c$.
The offset is the same for every query, so it adds the same bonus to candidate $c$ in every ranking of the task. 
Centering the queries removes it exactly. Centering the candidates subtracts the same amount from every candidate's score for a given query, so it changes rankings only through re-normalization; we therefore analyze query centering. The question is then when removing the offset helps. We answer it in four steps.

\textbf{Training on a task removes the benefit of centering on it.} We train Qwen2-VL-2B with LoRA (rank 32) using UME-R1's training code and losses (contrastive loss on both readouts and language-modeling loss on the reasoning traces) on 19 MMEB-train image tasks (2,992 pairs each, one epoch), and evaluate on 20 MMEB image classification and QA tasks, 10 trained and 10 unseen, replaying UME-R1-2B's reasoning traces. This reproduces the released models' pattern: centering changes accuracy by $-$0.6 / $-$0.9 points on the trained tasks and by +2.9 / +2.2 on the unseen ones (no reasoning / reasoning). Removing the language-modeling loss (+2.7 / +2.4) or mixing tasks within a batch (+4.1 / +5.0) does not remove the gain on unseen tasks. To test whether training on a task is the cause, we hold five trained tasks out of training while keeping the number of training pairs fixed (within 1\%). Centering then helps on these tasks, and more so the narrower the training (Table~\ref{tab:leaveout}). Their original accuracy also drops (60.9 $\rightarrow$ 51.3 $\rightarrow$ 47.8, no reasoning, seed 0), as expected for unseen tasks. Training thus makes centering unnecessary on trained tasks.
Whatever the model can obtain from training covers only the trained tasks: subtracting a mean estimated from training embeddings, either fixed after training or learned as a layer during training (a BatchNorm-style running mean or a learned mixture of running means), matches test-time centering on the trained tasks; on the unseen ones, a fixed training mean recovers only about a third of its gain and the learned layers little or none (Table~\ref{tab:trainmean}). The unseen part needs the test task's own mean, which indicates why centering works as test-time adaptation.

\begin{table}[!htbp]
\centering
\small
\setlength{\tabcolsep}{4pt}
\caption{Training-derived means vs.\ test-time centering on our UME-recipe model (Hit@1, no reasoning / reasoning; 10 trained and 10 unseen tasks; one seed). Layers are trained with the model and frozen at test time.}
\label{tab:trainmean}
\begin{tabular}{lcc}
\toprule
 & Trained & Unseen \\
\midrule
No centering & 64.1 / 66.6 & 55.3 / 57.3 \\
Test-time centering & 63.5 / 65.7 & \textbf{58.2} / \textbf{59.5} \\
Fixed training mean & 63.5 / 65.8 & 56.4 / 58.1 \\
BatchNorm-style layer & 64.2 / 65.5 & 53.5 / 53.9 \\
Mixture-of-means layer & 63.0 / 64.3 & 54.3 / 55.7 \\
\quad + loss before and after layer & 63.8 / 65.3 & 55.8 / 57.5 \\
\bottomrule
\end{tabular}
\end{table}

\begin{table}[!htbp]
\centering
\footnotesize
\setlength{\tabcolsep}{5pt}
\caption{Centering gain on five held-out MMEB-train tasks vs.\ number of training tasks (ours). NR / R: no reasoning / reasoning.}
\label{tab:leaveout}
\begin{tabular}{lccc}
\toprule
Training tasks & Five tasks trained & NR & R \\
\midrule
19, seed 0 & yes & $-$0.92 & $-$0.94 \\
19, seed 1 & yes & $-$0.64 & $-$0.02 \\
14, seed 0 & no & +0.52 & +0.92 \\
14, seed 1 & no & +0.16 & +0.82 \\
7, seed 0 & no & +1.26 & +2.80 \\
\bottomrule
\end{tabular}
\end{table}

\begin{table*}[t]
\centering
\footnotesize
\setlength{\tabcolsep}{4pt}
\caption{Queries fixed and broken by query centering only (\% of queries), net Hit@1 change (points) and median $|\Delta s|$ (in standard deviations of $s$) for fixed and broken queries; no-reasoning and reasoning readouts. Released models: all Hit@1 tasks of MMEB-V2, i.e., its 20 IND and 16 OOD image tasks and the 18 video tasks (up to 1,000 queries per task); visual-document tasks (NDCG@5) are not included. $^\ast$Our UME-recipe model, evaluated on its 10 trained (IND) and 10 unseen (OOD) image tasks. Non-reasoning embedders have a single readout.}
\label{tab:e1}
\begin{tabular}{llcccccccccc}
\toprule
 & & \multicolumn{5}{c}{No reasoning} & \multicolumn{5}{c}{Reasoning} \\
\cmidrule(lr){3-7}\cmidrule(lr){8-12}
 & & & & & \multicolumn{2}{c}{$|\Delta s|$} & & & & \multicolumn{2}{c}{$|\Delta s|$} \\
\cmidrule(lr){6-7}\cmidrule(lr){11-12}
Model & Tasks & Fixed & Broken & Net & Fixed & Broken & Fixed & Broken & Net & Fixed & Broken \\
\midrule
Ours, seed 0$^\ast$ & IND & 3.30 & 5.97 & $-$2.67 & 0.44 & 0.44 & 2.88 & 5.47 & $-$2.59 & 0.48 & 0.48 \\
 & OOD & 6.28 & 3.67 & +2.61 & 1.07 & 0.46 & 5.44 & 3.59 & +1.85 & 0.91 & 0.50 \\
Ours, seed 1$^\ast$ & IND & 3.21 & 5.61 & $-$2.40 & 0.39 & 0.38 & 3.09 & 5.11 & $-$2.02 & 0.58 & 0.48 \\
 & OOD & 6.38 & 3.47 & +2.91 & 1.20 & 0.46 & 5.54 & 3.44 & +2.10 & 1.20 & 0.50 \\
\midrule
UME-R1-2B & IND & 2.21 & 2.85 & $-$0.64 & 0.36 & 0.25 & 1.40 & 1.70 & $-$0.30 & 0.36 & 0.30 \\
 & OOD & 4.49 & 3.02 & +1.47 & 0.71 & 0.34 & 3.38 & 1.99 & +1.39 & 0.83 & 0.30 \\
 & Video & 6.99 & 5.17 & +1.82 & 0.91 & 0.49 & 7.19 & 4.60 & +2.59 & 0.88 & 0.45 \\
UME-R1-7B & IND & 2.04 & 3.04 & $-$1.00 & 0.26 & 0.24 & 1.51 & 2.03 & $-$0.52 & 0.31 & 0.31 \\
 & OOD & 4.44 & 2.58 & +1.86 & 1.07 & 0.38 & 4.09 & 1.96 & +2.13 & 1.16 & 0.32 \\
 & Video & 8.50 & 4.70 & +3.81 & 2.00 & 0.62 & 4.87 & 3.66 & +1.21 & 0.56 & 0.34 \\
PLUME-2B & IND & 4.13 & 4.75 & $-$0.61 & 0.62 & 0.38 & 3.02 & 4.52 & $-$1.50 & 0.42 & 0.37 \\
 & OOD & 4.96 & 4.69 & +0.27 & 0.88 & 0.54 & 4.09 & 4.56 & $-$0.47 & 0.68 & 0.49 \\
 & Video & 9.08 & 7.70 & +1.38 & 1.02 & 0.58 & 7.52 & 6.31 & +1.20 & 0.79 & 0.51 \\
RIME-2B & IND & 2.67 & 3.45 & $-$0.78 & 0.45 & 0.41 & 2.53 & 3.58 & $-$1.05 & 0.47 & 0.37 \\
 & OOD & 3.56 & 2.89 & +0.67 & 0.64 & 0.35 & 3.20 & 2.91 & +0.29 & 0.68 & 0.44 \\
 & Video & 5.90 & 4.63 & +1.27 & 0.58 & 0.35 & 5.12 & 3.78 & +1.34 & 0.58 & 0.37 \\
TWN-4B & IND & 3.00 & 3.46 & $-$0.46 & 0.35 & 0.28 & 2.71 & 2.99 & $-$0.28 & 0.35 & 0.28 \\
 & OOD & 3.26 & 2.47 & +0.79 & 0.64 & 0.37 & 2.62 & 2.20 & +0.42 & 0.58 & 0.39 \\
 & Video & 6.87 & 4.62 & +2.25 & 0.76 & 0.47 & 5.94 & 4.08 & +1.87 & 0.78 & 0.44 \\
\midrule
VLM2Vec-V2.0 & IND & 3.12 & 6.08 & $-$2.96 & 0.55 & 0.76 & -- & -- & -- & -- & -- \\
 & OOD & 4.12 & 3.81 & +0.31 & 0.64 & 0.51 & -- & -- & -- & -- & -- \\
 & Video & 5.49 & 3.95 & +1.53 & 0.84 & 0.57 & -- & -- & -- & -- & -- \\
Qwen3-VL-Emb.-2B & IND & 2.56 & 4.01 & $-$1.46 & 0.43 & 0.36 & -- & -- & -- & -- & -- \\
 & OOD & 1.83 & 3.52 & $-$1.69 & 0.29 & 0.50 & -- & -- & -- & -- & -- \\
 & Video & 3.61 & 4.90 & $-$1.30 & 0.36 & 0.37 & -- & -- & -- & -- & -- \\
Qwen3-VL-Emb.-8B & IND & 2.03 & 3.46 & $-$1.43 & 0.47 & 0.29 & -- & -- & -- & -- & -- \\
 & OOD & 1.53 & 3.12 & $-$1.59 & 0.29 & 0.49 & -- & -- & -- & -- & -- \\
 & Video & 3.01 & 4.02 & $-$1.02 & 0.30 & 0.31 & -- & -- & -- & -- & -- \\
\bottomrule
\end{tabular}
\end{table*}

\textbf{On IND tasks the offset only decides near-ties; on OOD tasks it overrules clear query preferences.} A query is \emph{fixed} if it is wrong before query centering and right after, and \emph{broken} if the reverse. Its \emph{rival} $r$ is the candidate that wins instead of the correct one $y$ (the original top-1 for a fixed query, the new top-1 for a broken one). We measure the \emph{query margin} $|\Delta s| = |s(q,y)-s(q,r)|$ with $s(q,c)=(\hat q-u)\cdot\hat c$, in units of the standard deviation of $s(q,\cdot)$ over the query's 10 highest-$s$ candidates (Table~\ref{tab:e1}). Since query centering ranks by $s$ alone, the offset of a fixed query's rival must have exceeded the correct answer's by more than this margin (and the reverse for a broken query). On IND tasks, query centering only flips near-ties ($|\Delta s|$ of 0.24--0.76 for fixed and broken queries alike) that the offset had more often resolved toward the correct answer, so it costs for every model. On OOD tasks, the fixed queries are cases where the offset overruled a clear query preference ($|\Delta s|$ of 0.64--1.20), for our models, the five reasoning embedders and VLM2Vec. Qwen3-VL-Embedding has few such cases (OOD fixed $|\Delta s|$ 0.29), and query centering costs for it everywhere. The reasoning readout shows the same pattern (Table~\ref{tab:e1}, right): near-ties on IND tasks ($|\Delta s|$ of 0.28--0.58) and overruled query preferences on OOD tasks (fixed $|\Delta s|$ of 0.58--1.20). Video tasks behave like OOD tasks: query centering helps every model except Qwen3-VL-Embedding, and fixed queries again had clear preferences ($|\Delta s|$ of 0.58--2.00 without reasoning, 0.56--0.88 with reasoning). VLM2Vec, which is not generatively trained, shows the same OOD pattern (Tables~\ref{tab:e1} and~\ref{tab:magnet_steal}), but centering costs it more on IND tasks (net $-$2.96), so its overall gain stays small.

\begin{figure*}[p]
\centering
\includegraphics[width=\textwidth]{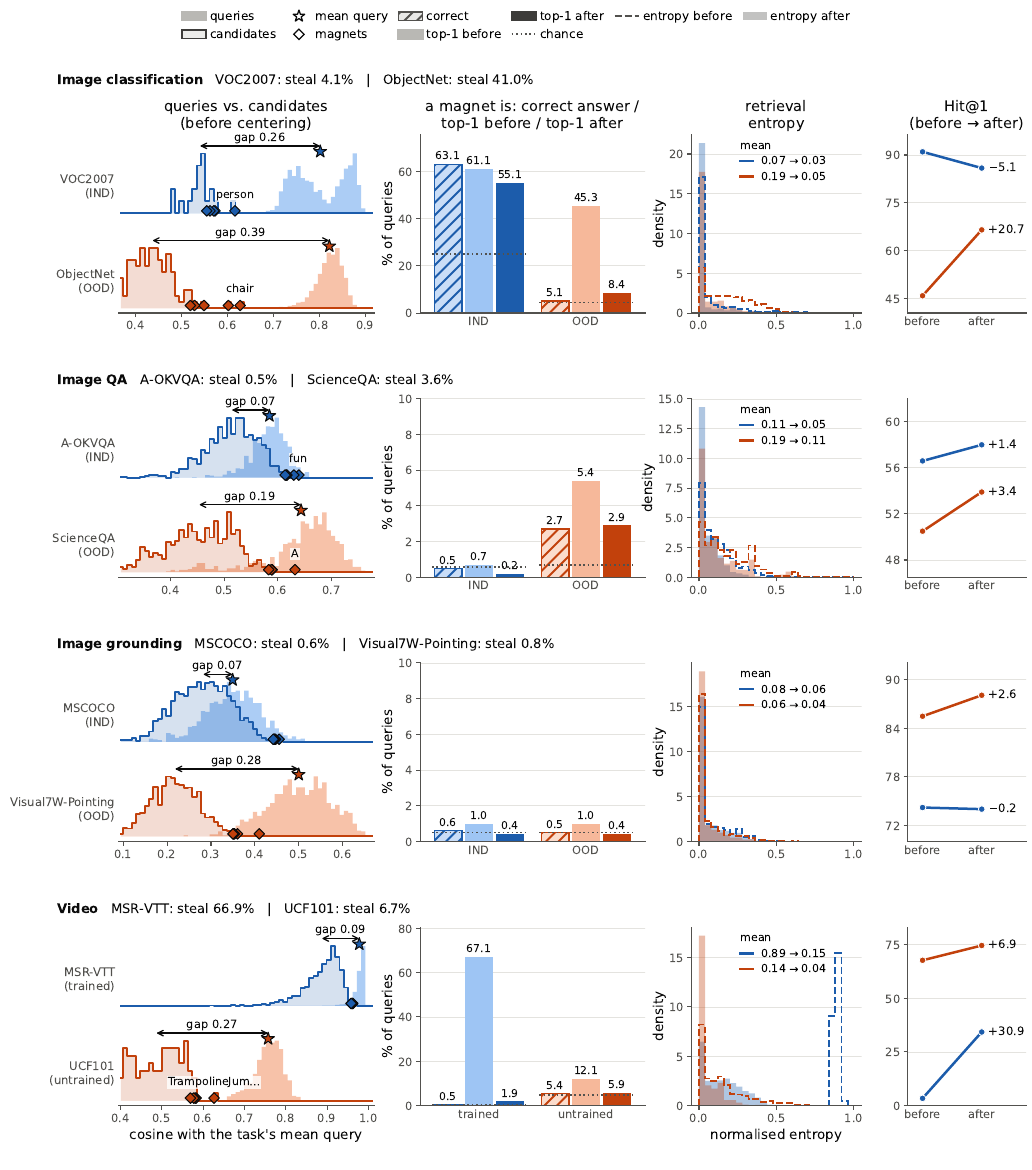}
\caption{IND vs.\ OOD task pairs, UME-R1-7B (no reasoning); video: trained (MSR-VTT) vs.\ untrained (UCF101) format. Row headers: \% of queries stolen by magnets. Column 1: cosine of queries and candidates with the task's mean query, before centering; magnets are the five largest-offset candidates. Column 2: \% of queries whose correct answer, top-1 before centering, or top-1 after centering is a magnet (dotted: chance). Column 3: retrieval entropy (softmax over candidates, temperature 0.02) before (dashed) and after (filled) centering. Column 4: Hit@1 before and after centering. Table~\ref{tab:magnet_pairs_r} gives the same quantities for the reasoning readout.}
\label{fig:magnet_pairs}
\end{figure*}

\textbf{Query collapse sets how many rankings change; magnets set whether centering helps.} How many rankings change is set by \emph{query collapse}, the mean pairwise cosine of a task's queries (Table~\ref{tab:geo}): across tasks it correlates with the share of queries whose top-1 changes (Figure~\ref{fig:cos_flip}). Collapse also correlates with the gain from centering, but more weakly (Spearman up to +0.44, Table~\ref{tab:geo}), because it does not set the sign. We call the five largest-offset candidates of a query's candidate set \emph{magnets}: a fixed bonus helps when the magnets are frequent correct answers and steals queries otherwise. Figure~\ref{fig:magnet_pairs} shows one IND/OOD pair per category for UME-R1-7B (no-reasoning readout; Table~\ref{tab:magnet_pairs_r} gives both readouts). Before centering, OOD queries sit further from their candidates than IND queries in all four pairs and for both readouts, a trace of the task being untrained. Retrieval on OOD tasks also tends to be less decisive: the normalized entropy of the softmax over candidates is higher for ObjectNet and ScienceQA than for their IND counterparts (0.19 vs.\ 0.07 and 0.19 vs.\ 0.11; Figure~\ref{fig:magnet_pairs}, column 3; 0.17 vs.\ 0.07 and 0.16 vs.\ 0.11 for the reasoning readout, Table~\ref{tab:magnet_pairs_r}). Centering sharpens retrieval on all tasks, most where it was flattest (ObjectNet: 0.19 $\rightarrow$ 0.05), and on OOD tasks this goes together with the magnets losing their wins. Whether the shift costs accuracy depends on the magnets. VOC2007 and ObjectNet are about equally collapsed (0.64 vs.\ 0.68), but in VOC2007 the magnets are frequent answers (`person'; the correct answer is a magnet for 63.1\% of queries vs.\ 25\% by chance) and win about as often as they should (61.1\%), so the offset acts as a prior and centering costs 5.1 points (column 4). In ObjectNet the magnets (`chair') are the answer at chance level (5.1\%) but win 45.3\% of queries; centering cuts this to 8.4\% and gains 20.7. ScienceQA shows the same on a smaller scale (magnets win 5.4\% of queries but are the answer for 2.7\%). The reasoning readout behaves the same (Table~\ref{tab:magnet_pairs_r}): in ObjectNet its magnets win 49.6\% of queries while being the answer for 4.0\%, and centering cuts this to 7.4\% and gains 23.6; in VOC2007, centering costs 4.6. 

Across models (Table~\ref{tab:magnet_steal}), magnets steal 1.5--5.4 times more queries on OOD than on IND tasks (1.4--5.8 for the reasoning readout) and, for the no-reasoning readout, the most on video, for every model except Qwen3-VL-Embedding (about 1\% everywhere); centering brings this to 0.2--1.4\%. Changing only the answer distribution, by reweighting the test queries (centering then uses the weighted mean), confirms the direction: with balanced classes, centering's cost on VOC2007 disappears or nearly disappears for all five reasoning embedders and both readouts (at most $-$0.7 points; UME-R1-7B: $-$5.1 $\rightarrow$ +0.5 without reasoning, $-$4.6 $\rightarrow$ $-$0.7 with reasoning), and giving `chair' half of ObjectNet's weight turns UME-R1-7B's gain into a loss (+20.7 $\rightarrow$ $-$14.1 without reasoning, +23.6 $\rightarrow$ $-$15.5 with reasoning).

\begin{table*}[t]
\centering
\footnotesize
\setlength{\tabcolsep}{3pt}
\caption{The task pairs of Figure~\ref{fig:magnet_pairs} for both readouts of UME-R1-7B. Cos: mean pairwise query cosine. Gap: mean cosine of the queries with the task's mean query minus that of the candidates. Magnet: \% of queries whose correct answer / top-1 before / top-1 after query centering is a magnet. Entropy: normalized retrieval entropy before $\rightarrow$ after centering. $\Delta$: Hit@1 change from centering.}
\label{tab:magnet_pairs_r}
\begin{tabular}{lcccccccccc}
\toprule
 & \multicolumn{5}{c}{No reasoning} & \multicolumn{5}{c}{Reasoning} \\
\cmidrule(lr){2-6}\cmidrule(lr){7-11}
Task & Cos & Gap & Magnet & Entropy & $\Delta$ & Cos & Gap & Magnet & Entropy & $\Delta$ \\
\midrule
VOC2007 (IND) & 0.64 & 0.26 & 63.1 / 61.1 / 55.1 & 0.07 $\rightarrow$ 0.03 & $-$5.1 & 0.65 & 0.28 & 57.1 / 56.1 / 49.9 & 0.07 $\rightarrow$ 0.03 & $-$4.6 \\
ObjectNet (OOD) & 0.68 & 0.39 & 5.1 / 45.3 / 8.4 & 0.19 $\rightarrow$ 0.05 & +20.7 & 0.67 & 0.40 & 4.0 / 49.6 / 7.4 & 0.17 $\rightarrow$ 0.05 & +23.6 \\
\midrule
A-OKVQA (IND) & 0.34 & 0.07 & 0.5 / 0.7 / 0.2 & 0.11 $\rightarrow$ 0.05 & +1.4 & 0.35 & 0.09 & 0.4 / 0.5 / 0.1 & 0.11 $\rightarrow$ 0.05 & +0.4 \\
ScienceQA (OOD) & 0.41 & 0.19 & 2.7 / 5.4 / 2.9 & 0.19 $\rightarrow$ 0.11 & +3.4 & 0.42 & 0.20 & 2.2 / 3.3 / 2.0 & 0.16 $\rightarrow$ 0.09 & +3.2 \\
\midrule
MSCOCO (IND) & 0.12 & 0.07 & 0.6 / 1.0 / 0.4 & 0.08 $\rightarrow$ 0.06 & $-$0.2 & 0.13 & 0.06 & 0.6 / 0.8 / 0.5 & 0.08 $\rightarrow$ 0.06 & $-$0.1 \\
Visual7W-Pointing (OOD) & 0.25 & 0.28 & 0.5 / 1.0 / 0.4 & 0.06 $\rightarrow$ 0.04 & +2.6 & 0.24 & 0.26 & 0.5 / 0.8 / 0.4 & 0.07 $\rightarrow$ 0.04 & +2.4 \\
\midrule
MSR-VTT (trained) & 0.96 & 0.09 & 0.5 / 67.1 / 1.9 & 0.89 $\rightarrow$ 0.15 & +30.9 & 0.32 & 0.17 & 0.5 / 2.6 / 0.6 & 0.18 $\rightarrow$ 0.11 & +2.6 \\
UCF101 (untrained) & 0.57 & 0.27 & 5.4 / 12.1 / 5.9 & 0.14 $\rightarrow$ 0.04 & +6.9 & 0.55 & 0.24 & 4.9 / 9.6 / 5.4 & 0.11 $\rightarrow$ 0.04 & +2.9 \\
\bottomrule
\end{tabular}
\end{table*}

\begin{table*}[t]
\centering
\footnotesize
\setlength{\tabcolsep}{4pt}
\caption{Magnet stealing (\% of queries whose top-1 is a magnet but wrong), before $\rightarrow$ after query centering; no-reasoning and reasoning readouts. Released models: MMEB-V2's 20 IND and 16 OOD image tasks and the 10 video tasks in which every query has at least 20 candidates (queries with fewer candidates are skipped on all tasks); visual-document tasks are not included. $^\ast$Our UME-recipe model, evaluated on its 10 trained (IND) and 10 unseen (OOD) image tasks. Non-reasoning embedders have a single readout.}
\label{tab:magnet_steal}
\begin{tabular}{lcccccc}
\toprule
 & \multicolumn{3}{c}{No reasoning} & \multicolumn{3}{c}{Reasoning} \\
\cmidrule(lr){2-4}\cmidrule(lr){5-7}
Model & IND & OOD & Video & IND & OOD & Video \\
\midrule
Ours, seed 0$^\ast$ & 2.8 $\rightarrow$ 1.3 & 4.6 $\rightarrow$ 0.9 & -- & 2.3 $\rightarrow$ 1.2 & 4.3 $\rightarrow$ 0.8 & -- \\
Ours, seed 1$^\ast$ & 2.2 $\rightarrow$ 0.9 & 5.3 $\rightarrow$ 1.1 & -- & 2.3 $\rightarrow$ 1.2 & 5.0 $\rightarrow$ 0.8 & -- \\
\midrule
UME-R1-2B & 1.1 $\rightarrow$ 0.7 & 3.5 $\rightarrow$ 0.7 & 7.4 $\rightarrow$ 0.9 & 1.5 $\rightarrow$ 0.9 & 3.7 $\rightarrow$ 0.8 & 6.3 $\rightarrow$ 1.0 \\
UME-R1-7B & 0.9 $\rightarrow$ 0.5 & 4.9 $\rightarrow$ 0.8 & 29.5 $\rightarrow$ 1.4 & 0.9 $\rightarrow$ 0.5 & 5.2 $\rightarrow$ 1.1 & 4.5 $\rightarrow$ 1.2 \\
PLUME-2B & 1.4 $\rightarrow$ 0.6 & 3.0 $\rightarrow$ 0.4 & 6.5 $\rightarrow$ 0.6 & 1.4 $\rightarrow$ 0.6 & 2.0 $\rightarrow$ 0.4 & 5.8 $\rightarrow$ 0.9 \\
RIME-2B & 1.0 $\rightarrow$ 0.6 & 2.6 $\rightarrow$ 0.9 & 4.5 $\rightarrow$ 1.0 & 1.1 $\rightarrow$ 0.7 & 2.6 $\rightarrow$ 0.9 & 4.2 $\rightarrow$ 1.0 \\
TWN-4B & 1.6 $\rightarrow$ 1.1 & 2.4 $\rightarrow$ 0.8 & 8.2 $\rightarrow$ 1.4 & 1.3 $\rightarrow$ 0.8 & 2.3 $\rightarrow$ 1.0 & 7.2 $\rightarrow$ 1.3 \\
\midrule
VLM2Vec-V2.0 & 1.4 $\rightarrow$ 0.5 & 2.6 $\rightarrow$ 0.2 & 6.2 $\rightarrow$ 0.9 & -- & -- & -- \\
Qwen3-VL-Emb.-2B & 1.4 $\rightarrow$ 0.7 & 1.0 $\rightarrow$ 0.4 & 1.0 $\rightarrow$ 0.2 & -- & -- & -- \\
Qwen3-VL-Emb.-8B & 1.1 $\rightarrow$ 0.6 & 1.0 $\rightarrow$ 0.5 & 1.1 $\rightarrow$ 0.3 & -- & -- & -- \\
\bottomrule
\end{tabular}
\end{table*}

\textbf{Magnets are training favorites on images and a product of collapsed queries on video.} On images, magnets are largely the model's training favorites. Across candidates, how often a candidate's text is a positive in UME-R1's training data correlates with how often it is a correct test answer on IND tasks, but not on OOD tasks (Spearman over candidates, averaged over tasks: +0.23 vs.\ +0.05, UME-R1); the magnets themselves are frequent training positives on both ($\log(1+\text{count})$ 2.4--3.0 vs.\ 2.05 for the median candidate on IND, 1.7--2.0 vs.\ 0.90 on OOD). For example, `chair' is a positive 735 times in training; it is frequent among VOC2007's answers (100 queries) but rare among ObjectNet's (16). On video, candidates are absent from the training text; instead the no-reasoning readout's queries are the most collapsed. In MSR-VTT (UME-R1-7B, no reasoning, mean query cosine 0.96), queries and candidates are both collapsed, so retrieval is nearly flat and magnets win 67.1\% of queries while being the answer for 0.5\%; centering lifts Hit@1 from 3.4 to 34.3 (Figure~\ref{fig:magnet_pairs}). Across video tasks, magnets steal 29.5\% of UME-R1-7B's queries on average; its reasoning readout lowers this to 4.5\%, but does not change magnet stealing on images. Its video queries are far less collapsed (MSR-VTT: mean query cosine 0.32 vs.\ 0.96; Table~\ref{tab:magnet_pairs_r}), so its magnets win only 2.6\% of queries and centering adds 2.6 points instead of 30.9. This is why centering shrinks UME-R1-7B's reasoning gain: its reasoning readout already avoids most of the stealing that centering removes from the no-reasoning readout.

\textbf{Summary.} Every score carries a fixed per-candidate offset. On trained tasks, training aligns it with the answer distribution, so it is a useful prior and centering only flips near-ties. On unseen tasks and on the no-reasoning readout's collapsed video queries, it favors magnets that are not the answers and overrules clear query preferences; centering removes it. Because none of the training-derived means we tried recovers this, centering needs the test task's own mean, i.e., it works as test-time adaptation.

\section{Qualitative Results}

\begin{figure*}[t]
    \centering
    \includegraphics[width=\textwidth]
        {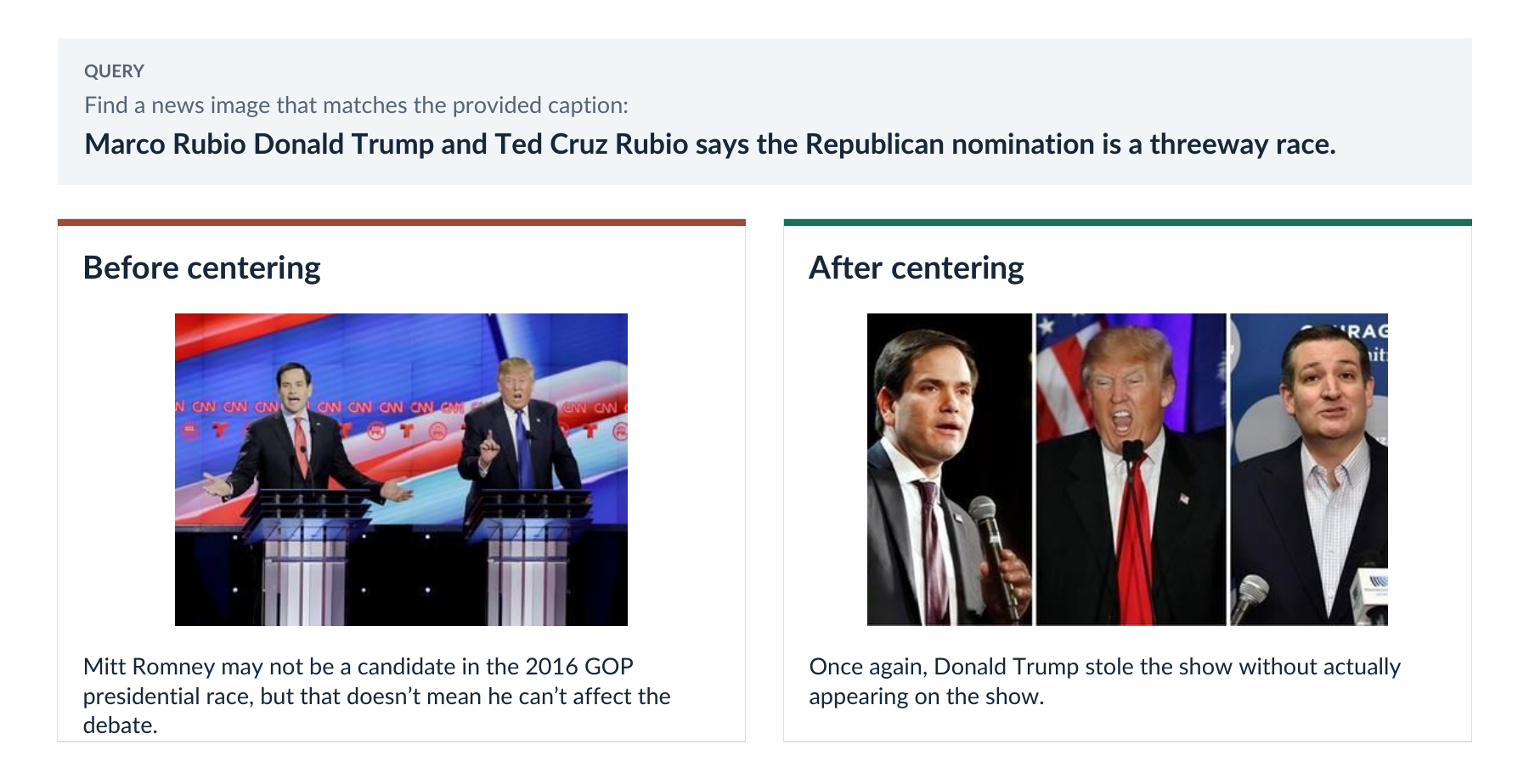}

    \vspace{0.8em}

    \includegraphics[width=\textwidth]
        {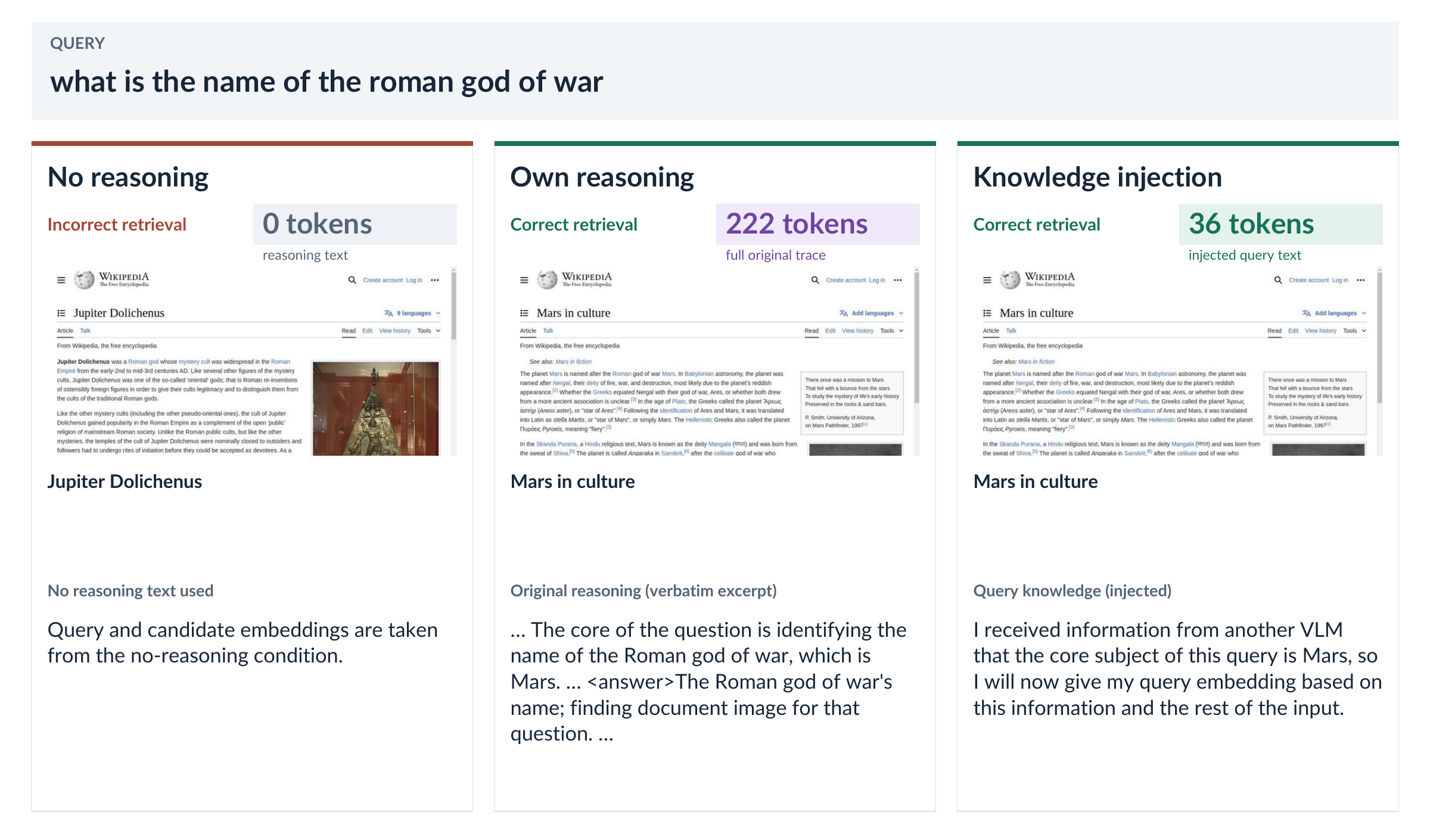}

    \caption{
        Qualitative retrieval examples with UME-R1-7B.
\textbf{Top:} The original result omits Cruz, one of the three
people named in the query; centering retrieves an image showing
all three. This is consistent with the hypothesis that centering
suppresses shared embedding directions that are unhelpful for
distinguishing relevant candidates.
\textbf{Bottom:} The original reasoning explicitly identifies Mars, and both
own reasoning and knowledge injection retrieve the correct
document. Injection supplies a concise, explicit retrieval cue
in 36 tokens, compared with the 222-token original trace,
achieving the same top-ranked result.
    }
    \label{fig:qual_centering_knowledge}
\end{figure*}

\begin{figure*}[t]
    \centering
    \includegraphics[width=\textwidth]
        {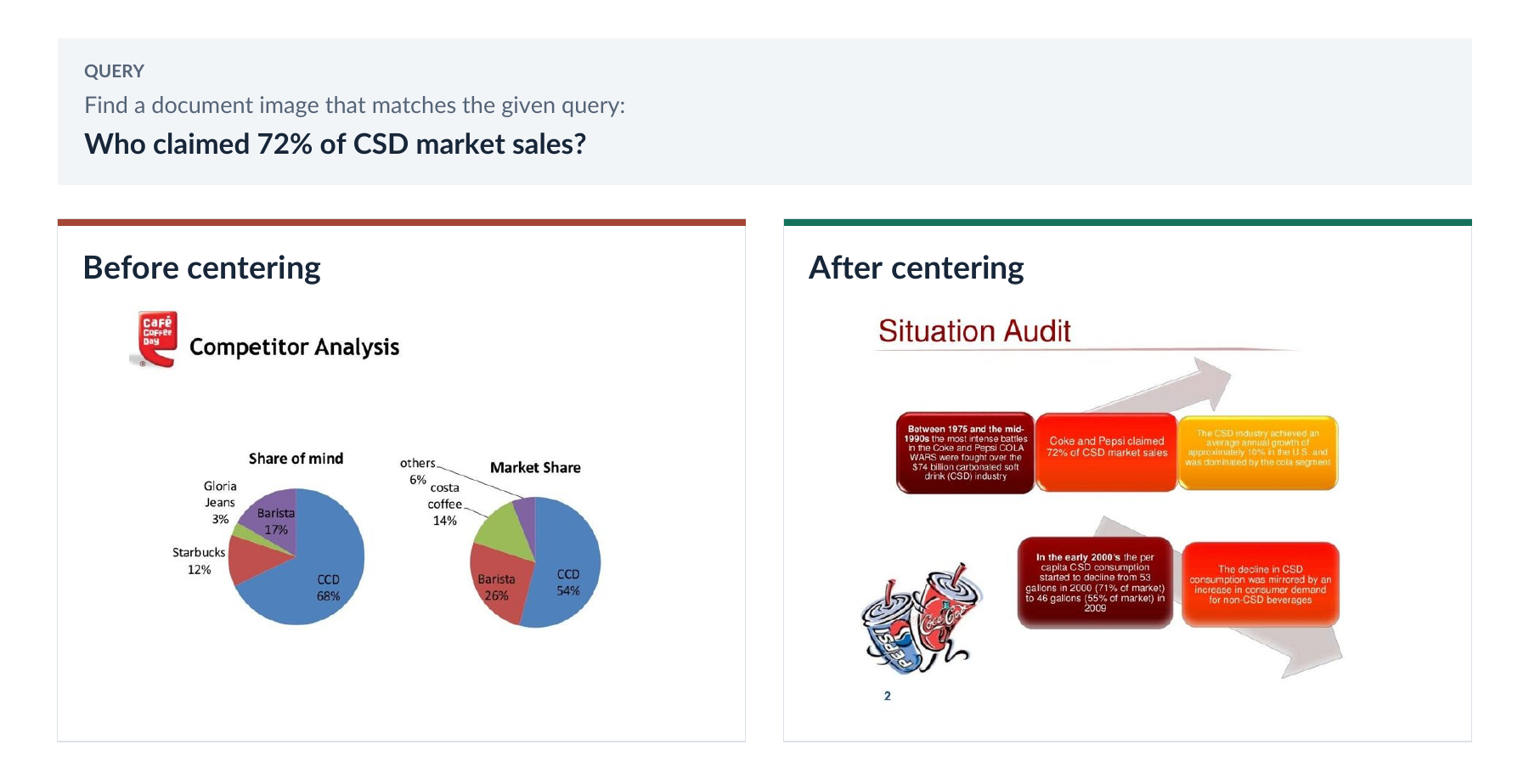}

    \vspace{0.8em}

    \includegraphics[width=\textwidth]
        {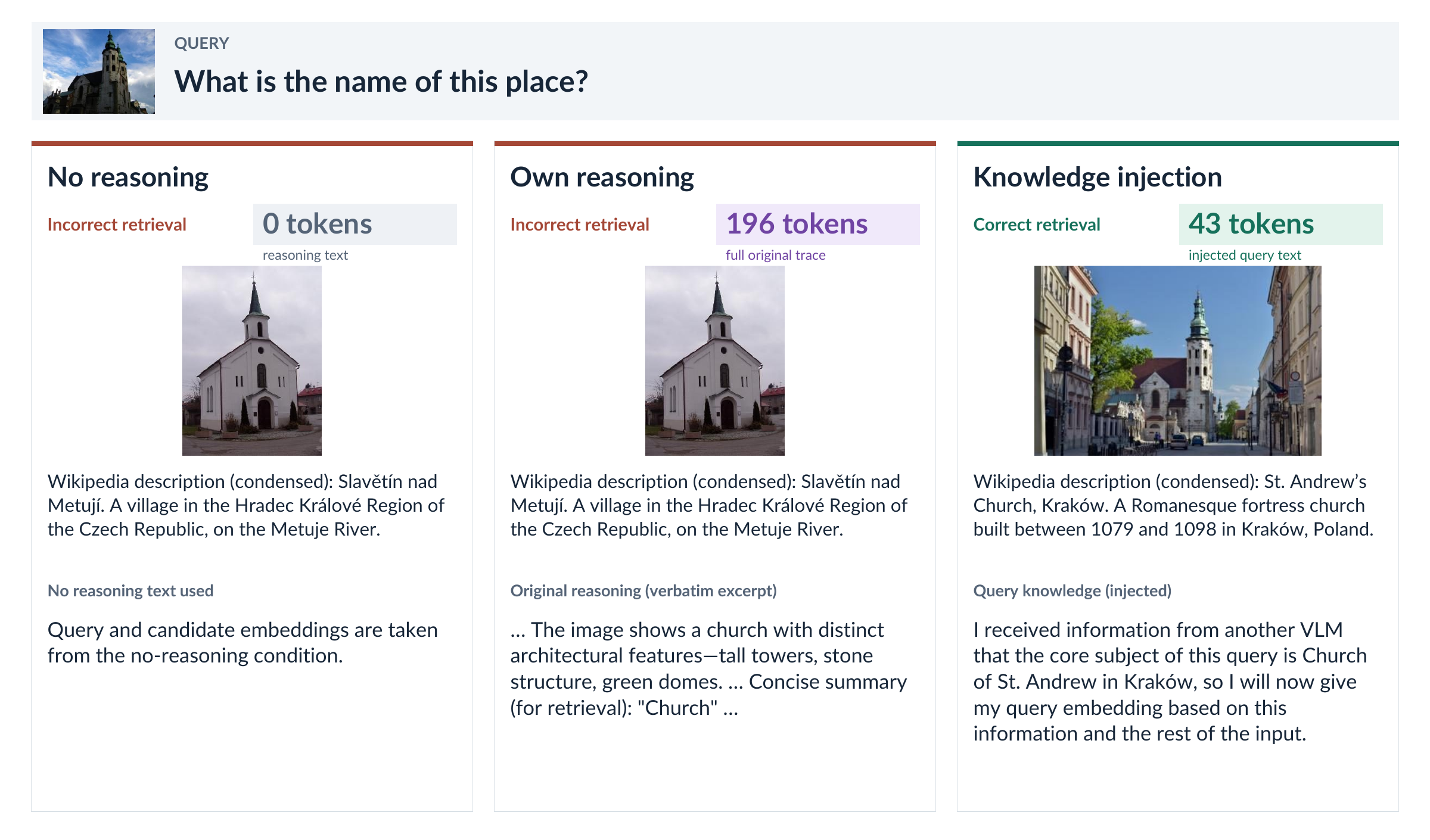}

    \caption{
        Qualitative retrieval examples with UME-R1-2B.
    \textbf{Top:} The original retrieval matches the broad theme
    of market share but concerns coffee rather than carbonated
    soft drinks. Centering retrieves the slide explicitly identifying
    Coke and Pepsi as claiming 72\% of CSD sales, consistent with
    suppressing shared embedding directions that do not help
    distinguish relevant candidates.
    \textbf{Bottom:} Both no reasoning and own reasoning retrieve an incorrect
church image. The 196-token reasoning trace reduces the landmark
to the generic category ``Church,'' while the 43-token injected
text explicitly names St.~Andrew's Church in Kraków, providing
a specific retrieval cue and recovering the matching
image-description pair.
    }
    \label{fig:qual_centering_knowledge_ume2b}
\end{figure*}

\begin{figure*}[t]
    \centering
    \includegraphics[width=\textwidth]
        {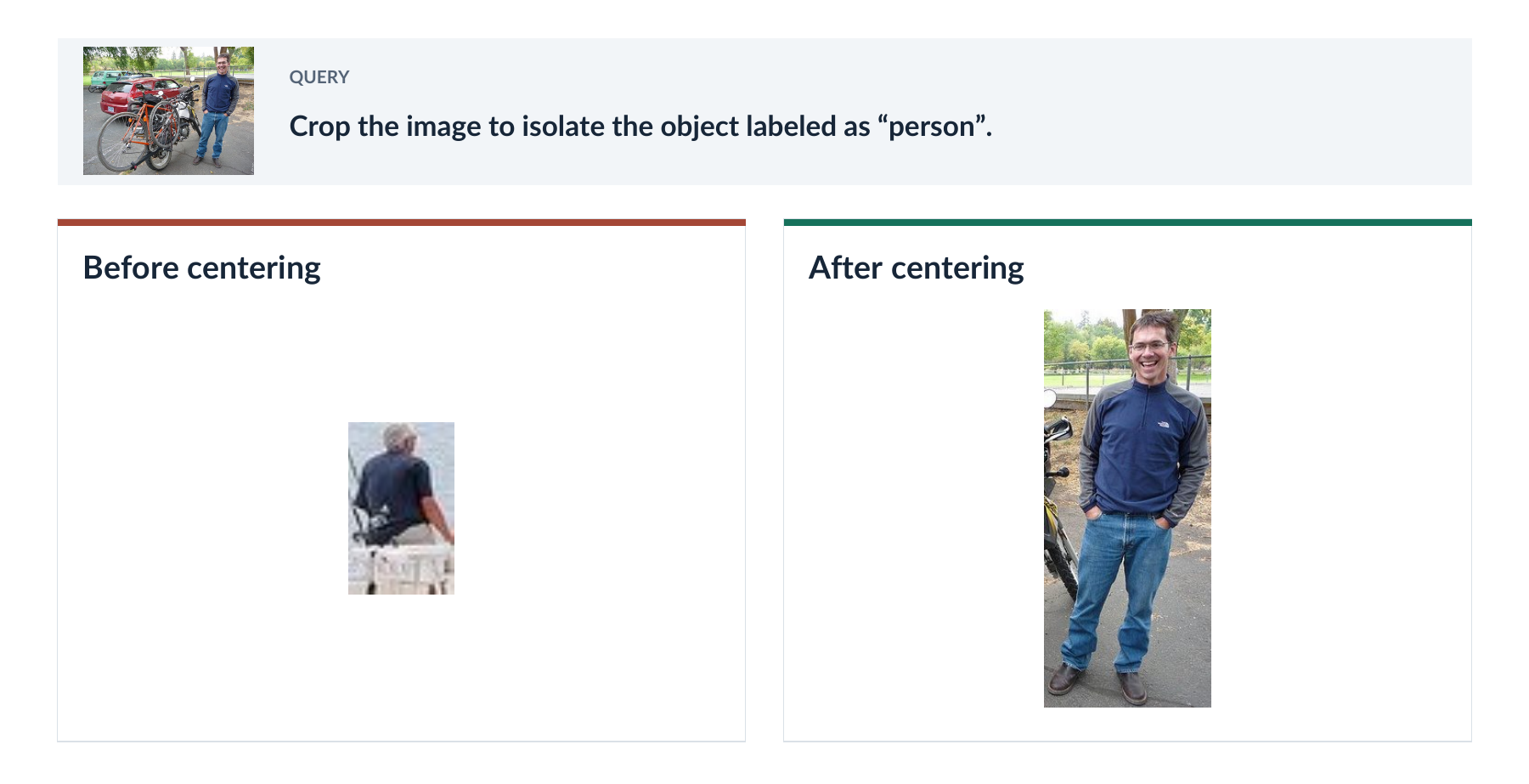}

    \vspace{0.8em}

    \includegraphics[width=\textwidth]
        {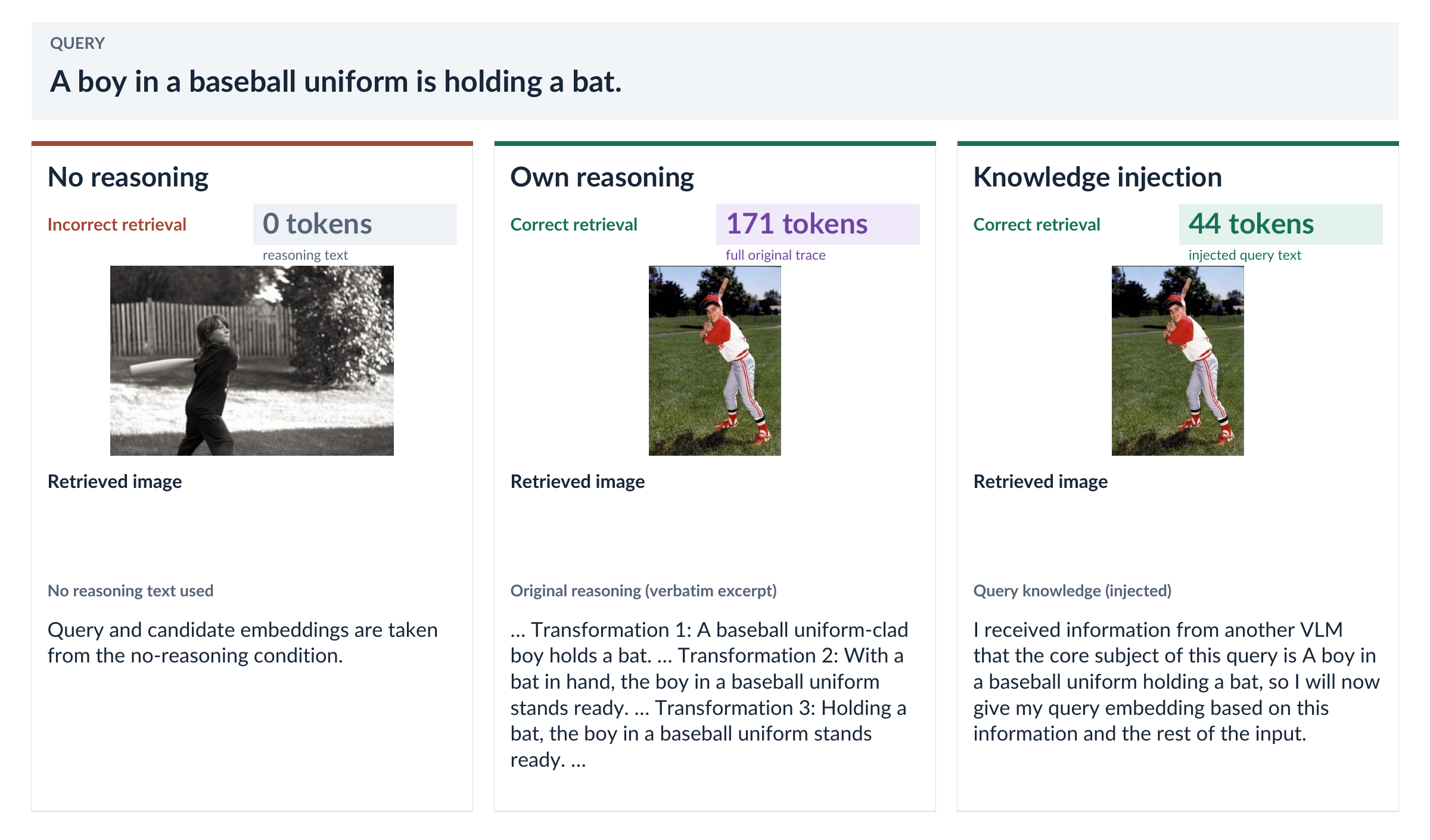}

    \caption{
        Qualitative retrieval examples with RIME-2B.
    \textbf{Top:} The original retrieval selects a different person,
    matching the object category but not the individual in the query
    image. Centering recovers the correct crop, consistent with the
    hypothesis that suppressing shared embedding directions improves
    discrimination between candidates of the same category.
    \textbf{Bottom:} Without reasoning, the retrieved image shows a child with a bat
but misses the requested baseball uniform. Both own reasoning
and knowledge injection recover the correct image: the former
paraphrases the query across 171 tokens, while the latter
restates its core subject in 44 tokens, achieving the same
top-ranked result without adding evident new factual knowledge.
    }
    \label{fig:qual_centering_knowledge_rime2b}
\end{figure*}

\begin{figure*}[t]
    \centering
    \includegraphics[width=\textwidth]
        {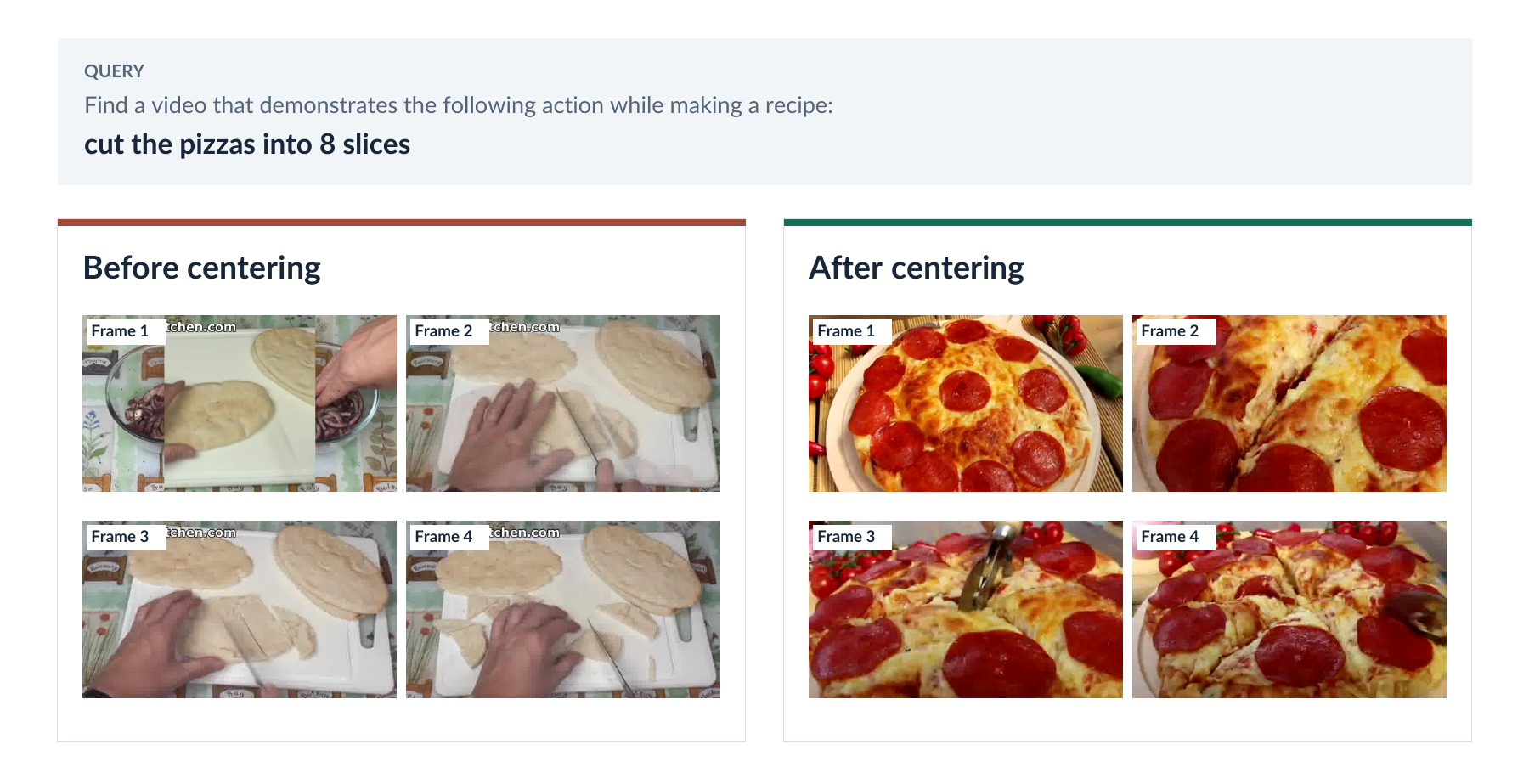}

    \vspace{0.8em}

    \includegraphics[width=\textwidth]
        {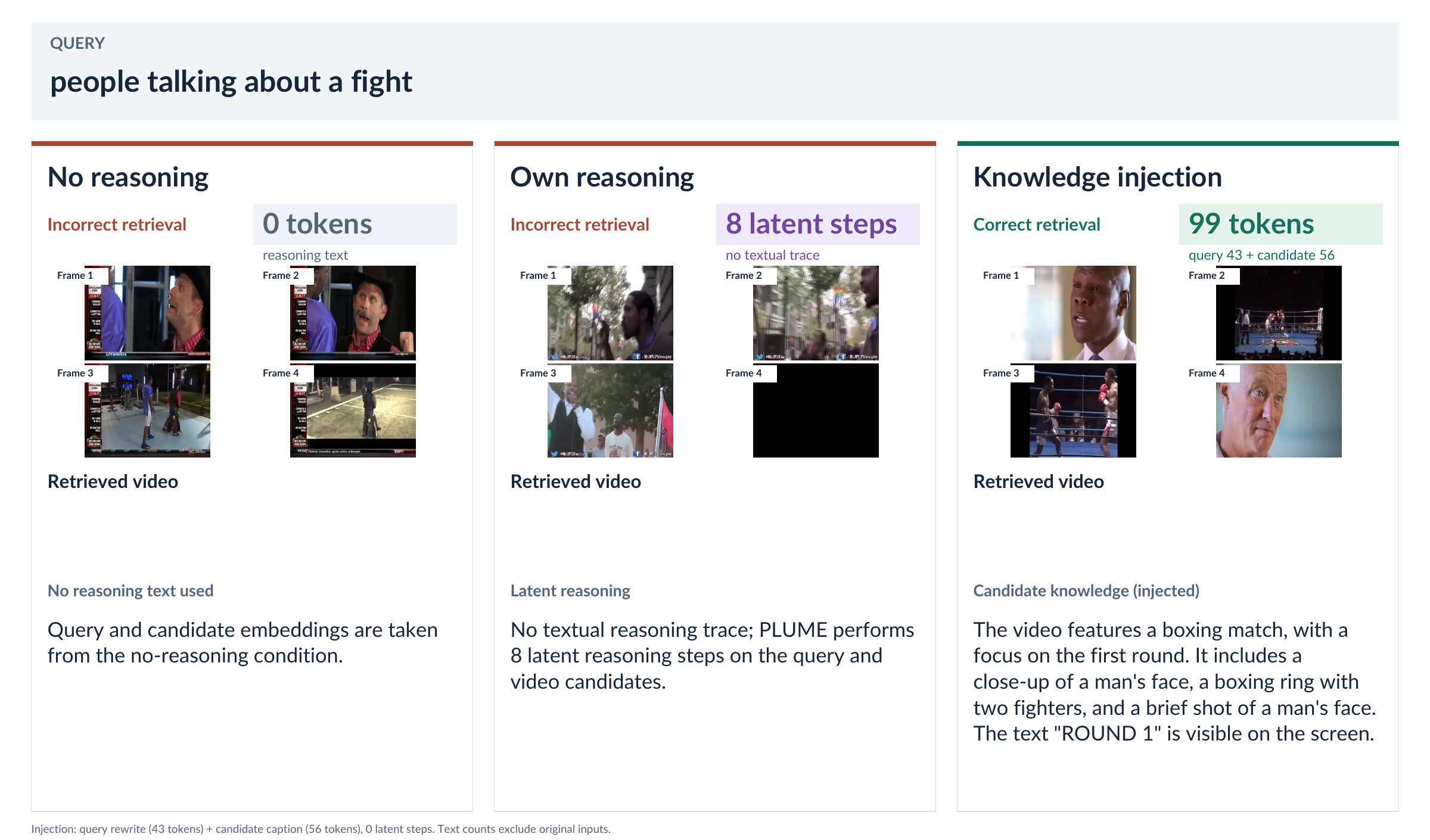}

    \caption{
    Qualitative retrieval examples with PLUME-2B.
    \textbf{Top:} The original retrieval captures the action of
    cutting food but returns flatbread rather than pizza.
    Centering recovers the relevant pizza-slicing video, consistent
    with the hypothesis that suppressing shared embedding directions (offset)
    helps distinguish candidates with similar actions but different
    objects.
    \textbf{Bottom:} Neither no reasoning nor eight-step latent reasoning retrieves
the relevant video; the latter returns people speaking outdoors.
Knowledge injection recovers boxing footage interspersed with
interviews, using a 43-token query rewrite and a 56-token caption
for the retrieved candidate. The caption explicitly describes
a boxing match, providing a concrete cue for the query's
reference to a fight.
    }
    \label{fig:qual_centering_knowledge_plume2b}
\end{figure*}

\begin{figure*}[t]
    \centering
    \includegraphics[width=\textwidth]
        {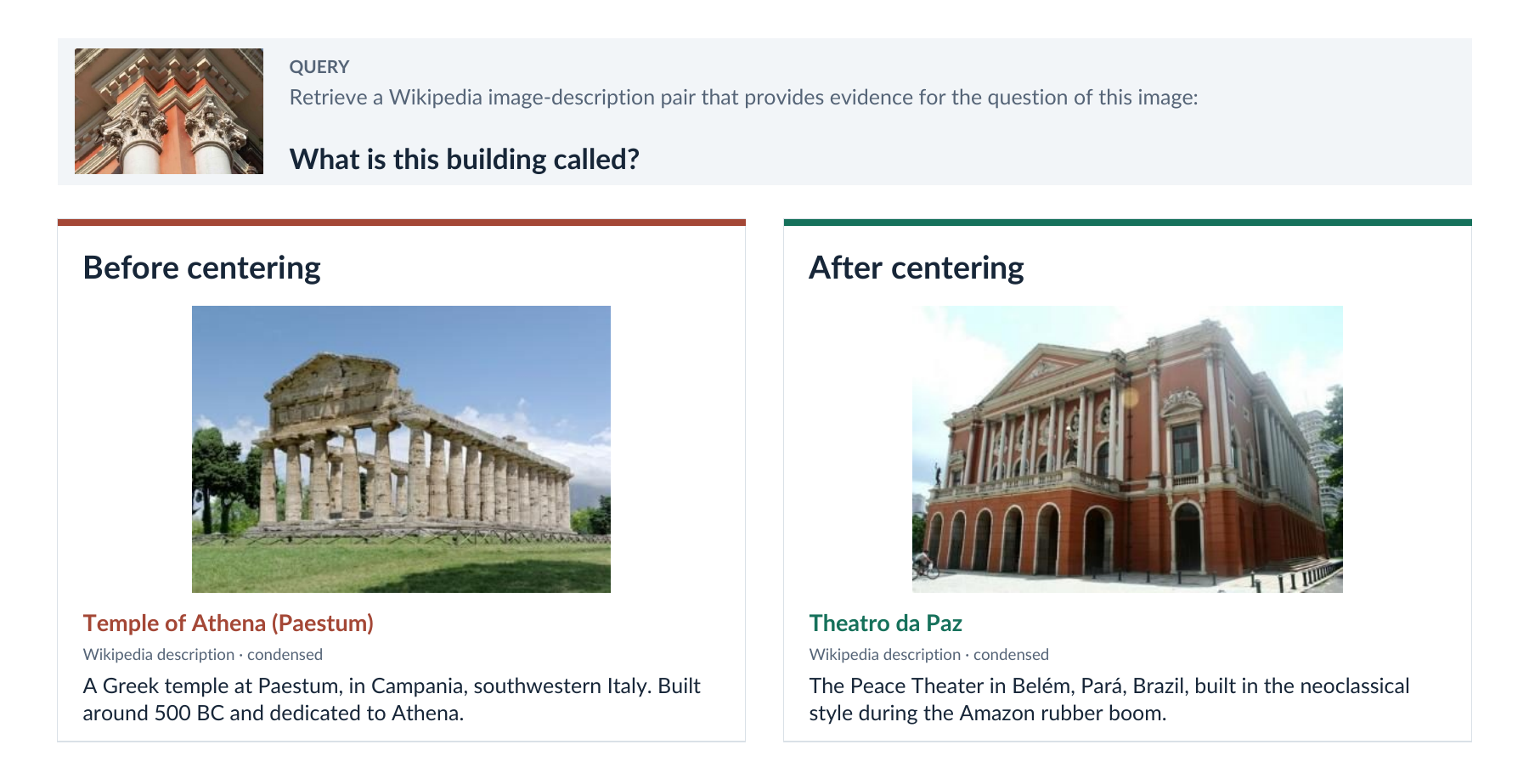}

    \vspace{0.8em}

    \includegraphics[width=\textwidth]
        {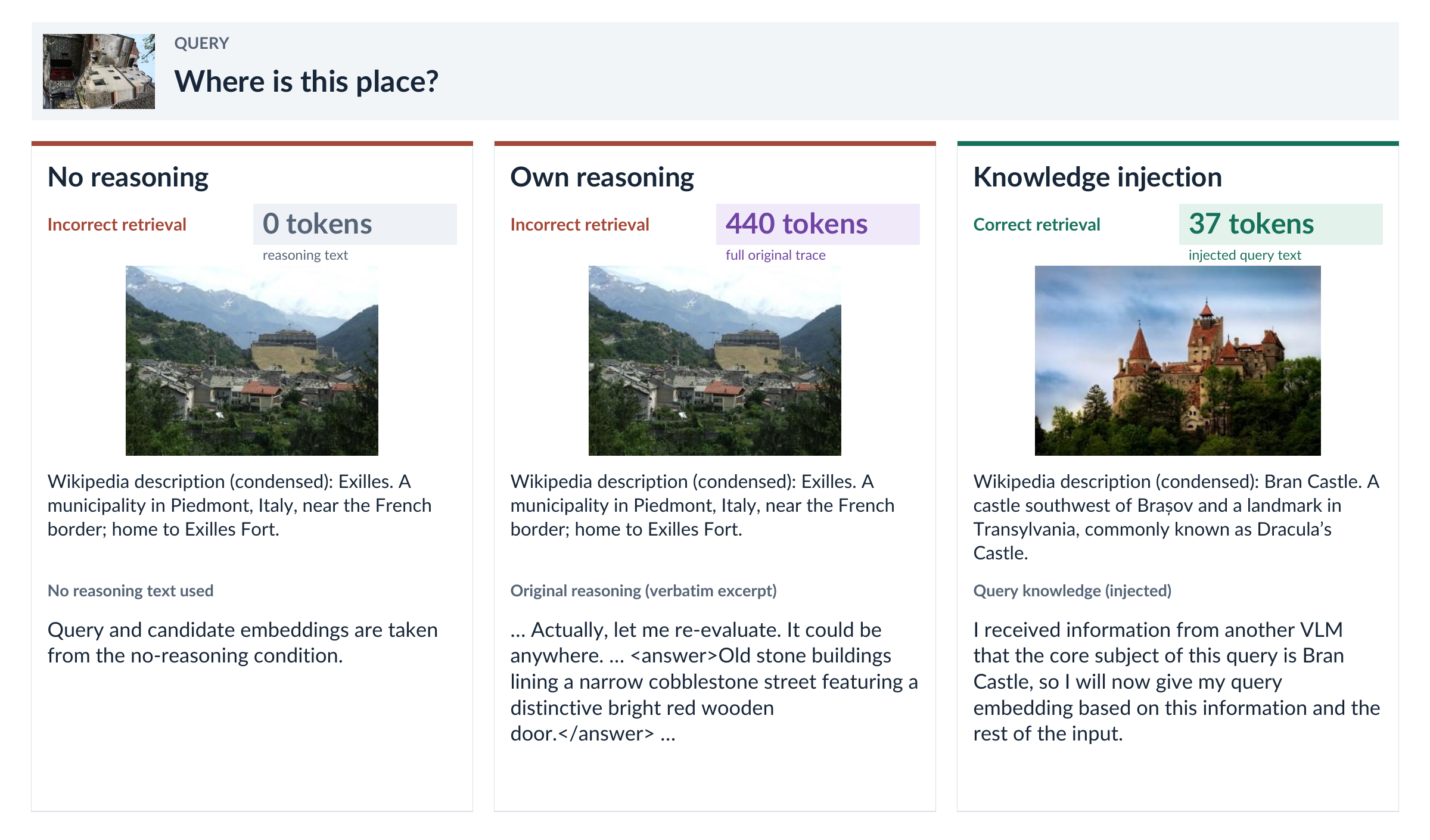}

    \caption{
        Qualitative retrieval examples with TWN-4B.
    \textbf{Top:} The original retrieval returns a Greek temple,
    sharing the query image's prominent columns but missing the
    building's identity. Centering recovers Theatro da Paz,
    consistent with the hypothesis that suppressing shared
    embedding directions helps distinguish specific landmarks
    beyond broad architectural similarities.
    \textbf{Bottom:} Both no reasoning and own reasoning retrieve Exilles rather
than the correct landmark. The 440-token reasoning trace
considers several locations before settling on a generic
description of stone buildings and a red door. The 37-token
injected text explicitly names Bran Castle, providing a specific
geographic cue and recovering the matching Wikipedia
image-description pair.
    }
    \label{fig:qual_centering_knowledge_twn4b}
\end{figure*}

Figures~\ref{fig:qual_centering_knowledge}--\ref{fig:qual_centering_knowledge_twn4b} illustrate the effects of centering and knowledge injection across five reasoning embedders.

\paragraph{Effect of centering.}
Our analysis in Section~\ref{sec:supp_mech} shows that candidate-specific offsets can favor frequently retrieved candidates over those better aligned with the individual query. The qualitative results illustrate retrieval failures consistent with this phenomenon. For instance, UME-R1-2B retrieves a document with broadly related market-share information but fails to identify the evidence requested by the CSD query (Fig.~\ref{fig:qual_centering_knowledge_ume2b}). Similarly, PLUME retrieves a video of cutting flatbread rather than pizza (Fig.~\ref{fig:qual_centering_knowledge_plume2b}), while RIME retrieves the wrong person despite matching the requested object category (Fig.~\ref{fig:qual_centering_knowledge_rime2b}). Centering recovers the correct matches in these examples, consistent with reducing the influence of shared embedding directions on candidate rankings.

\paragraph{Effect of knowledge injection.}
The three-condition comparisons distinguish cases where the
model's own reasoning supplies useful information from those
where it fails to identify the relevant entity. For UME-R1-7B,
the reasoning explicitly identifies Mars and retrieves the
correct document, as does knowledge injection
(Fig.~\ref{fig:qual_centering_knowledge}). Here, reasoning helps
relative to the no-reasoning baseline, but the same top-ranked
result is obtained with 36 tokens of injected text rather than
a lengthy 222-token trace. RIME likewise succeeds with both a 171-token
reasoning trace and a 44-token restatement of the query, without
evident additional factual knowledge
(Fig.~\ref{fig:qual_centering_knowledge_rime2b}).

In contrast, reasoning that does not resolve the landmark's
identity leaves the retrieval incorrect. UME-R1-2B reduces the
query image to the generic category ``Church,'' while TWN-4B
considers several locations before settling on a visual
description. Their 196- and 440-token traces return the same
incorrect top results as the no-reasoning baselines. Injecting
the specific names of St.~Andrew's Church and Bran Castle
recovers the correct matches using 43 and 37 tokens,
respectively
(Figs.~\ref{fig:qual_centering_knowledge_ume2b}
and~\ref{fig:qual_centering_knowledge_twn4b}).
These examples suggest that additional reasoning does not reliably compensate for
missing entity knowledge. 

\end{document}